\documentclass[11pt]{article}

\usepackage{multirow,hhline,makecell,fullpage,rotating,changepage,textcomp,color,subfigure,longtable,bbm,amsmath,amssymb,amsthm,mathrsfs,setspace,fancyhdr,graphicx,pdflscape,dsfont,mathtools,bbm,changepage,natbib,tabularx}
\usepackage{titling}
\usepackage[]{natbib}
\usepackage{tikz}
\usetikzlibrary{decorations.pathmorphing}
\usetikzlibrary{decorations.pathreplacing}
\usetikzlibrary{arrows}
\usepackage{pifont}
\usepackage{lettrine}

\usetikzlibrary{decorations.shapes}
\usetikzlibrary{decorations}
\usetikzlibrary{shapes.arrows}
\usepackage{pgfkeys}
\usetikzlibrary{backgrounds}
\usetikzlibrary{positioning}
\allowdisplaybreaks
\definecolor{webblue}{rgb}{0,0,0.6}

\usepackage{forest}
\usepackage[breaklinks]{hyperref}
\hypersetup{letterpaper=true, colorlinks=true, pagecolor= webblue,
  anchorcolor= webblue, citecolor= webblue, filecolor= webblue,
  linkcolor= webblue, menucolor= webblue, urlcolor= webblue,
  citebordercolor= 1 0 0, menubordercolor=1 0 0, pagebordercolor=1 0 0,
  urlbordercolor=1 0 0, runbordercolor=1 0 0}
\newtheorem{theorem}{Theorem}
\newtheorem{definition}{Definition}
\newtheorem{lemma}{Lemma}
\newtheorem{proposition}{Proposition}
\newtheorem{corollary}{Corollary}

\newtheorem{remark}{Remark}
\forestset{
  qtree/.style={
    baseline,
    for tree={
      parent anchor=south,
      child anchor=north,
      align=center,
      inner sep=1pt,
}}}

\usetikzlibrary{decorations.text}

\usetikzlibrary{arrows,calc}
\tikzset{>=stealth', help lines/.style={dashed, thick}, axis/.style={<->}, important line/.style={thick}, connection/.style={thick, dotted},
}

\begin{document}

\title{\huge{\textbf{An Economic Model of Consensus on Distributed Ledgers}}\thanks{We thank Yackolley Amoussou-Guenou, Alessandro Bonatti, Matthieu Bouvard, Andrea Canidio, Engin Iyidogan, Peter Klibanoff, Jacob Leshno, Ye Li, Simon Mayer, David Parkes, Doron Ravid, Diandian Ren, Thomas Rivera, Marciano Siniscalchi, Gerry Tsoukalas, Rakesh Vohra and Leifu Zhang, as well as seminar participants at AEA, ABFER, CBER, Federal Reserve Board Money Week, Hong Kong Conference for Fintech, AI, and Big Data in Business, Bank of Canada Payment Conference XI, IMF/WB Blockchain Summit, UNC-Chapel Hill DeFi Conference, Stony Brook Game Theory Conference, Fields-CFI Workshop on Mathematical Finance and Cryptocurrencies, Tel Aviv University Blockchain conference, Warwick Gillmore Fintech Conference, UWA Blockchain conference, CICF, INFORMS Annual Meeting, CESC at UC Berkeley, Massachusetts Fintech Hub, Global AI Finance Research Conference, Tokenonomics, Columbia CryptoEconomics Workshop, SKEMA-ESSEC Finance Workshop, and IC3 for helpful comments. Zhiguo He is grateful for support from the John E. Jeuck Endowment at the University of Chicago Booth School of Business. Zhiguo He and Jiasun Li are grateful for research grants from the Paris-Dauphine Partnership Foundation. Jiasun Li is grateful for support from the National Science Foundation Grant \#2337338}
}

\author{Hanna Halaburda\thanks{\href{mailto:hhalaburda@gmail.com}{\tt hhalaburda@gmail.com}. Stern School of Business, New York University.} \and
Zhiguo He\thanks{\href{mailto:hezhg@stanford.edu}{\tt hezhg@stanford.edu}. Graduate School of Business, Stanford University and NBER.}
\and
Jiasun Li\thanks{\href{mailto:jli29@gmu.edu}{\tt jli29@gmu.edu}. Costello College of Business, George Mason University.}}

\maketitle

\begin{abstract}
\onehalfspacing

We develop an economic framework with explicit incentive considerations for analyzing the Byzantine fault tolerance (BFT) problem. A novel contribution is to capture Byzantine nodes' arbitrary actions by \textit{Knightian uncertainty} and non-Byzantine nodes' responses by \textit{ambiguity aversion}, under which we formalize the consensus formation process in a dynamic game with preplay communication.   Consistent with the BFT literature, non-Byzantine nodes in our model operate under imperfect information and rely solely on local knowledge, emphasizing the role of higher-order belief updating.
Our baseline treats the communication parameters---the probabilities with which messages are delivered and forwarded---as exogenous primitives of the network environment and focuses the strategic analysis on rational nodes' commit decisions; an extension then shows that when these
probabilities are added back to the strategy space, the same commitment constraints
govern consensus outcomes, while costless continuum communication by itself does not
pin down forwarding behavior.
We characterize all symmetric equilibria, derive conditions under which successful consensus is possible, and show that the complementarity in commit decisions and the attention to worst-case scenarios implied by ambiguity aversion always permit consensus failure as an equilibrium outcome.
Our framework enriches traditional BFT protocols (which assume non-Byzantine nodes behave non-strategically), offers guidance for designing BFT-inspired blockchains in trustless environments, and also bridges the distributed consensus literature and game theoretical modeling.

\end{abstract}

\vspace{1in}


\thispagestyle{empty}

\clearpage
\newpage
\pagenumbering{arabic}

\doublespacing

\section{Introduction}

Blockchains feature computer nodes that rely on peer-to-peer communication to maintain their respective ledgers and achieve consensus, that is, to ensure that their respective ledgers keep the same record, even though some nodes may be faulty or hijacked by hackers (such nodes are called \textit{Byzantine faulty}, often abbreviated to {\em Byzantine}).
For decades, extensive research in the computer science literature has developed numerous results on how to tackle this challenge of reaching consensus even in the presence of Byzantine faulty nodes. These results are commonly known as Byzantine fault tolerant (BFT) protocols and have been major inspirations for designing many new blockchains (e.g., Ethereum's recent upgrade from a proof-of-work system to a proof-of-stake one).

However, a significant differentiation exists between conventional BFT protocols and blockchains. Traditional BFT protocols do not integrate incentives into their design, operating under the assumption that nodes are inherently ``honest''---that is to say, non-strategic. This assumption holds true in most distributed systems implemented within a single organization. In contrast, blockchain nodes are often unaffiliated entities that strive to maximize their individual payoffs. The presence of such strategic behaviors presents a new challenge when designing blockchain systems based on BFT protocols. Consequently, incentives must be an integral part of the protocol design, and we need economic analysis to shed light on the relevant forces at play, offer guidance on designing BFT protocols with explicit incentives, and identify trade-offs that arise in such environments. These considerations motivate our paper.

From an economics perspective, classic BFT protocols in the computer science literature have three key features: First, Byzantine nodes may behave arbitrarily, and both the system and non-Byzantine nodes are concerned with the ``worst case'' scenario regarding Byzantine nodes' arbitrary actions (consensus edge cases). Second, due to their distributed nature, each node only has and thus acts upon ``local'' information rather than ``global'' knowledge.\footnote{Here, we follow the network literature (e.g., \cite{galeotti2010network}) and use ``local'' information to indicate information that a node holds exclusively; our paper is about network communication among a set of computer nodes. ``Local'' versus ``global'' information is similar to private versus public information ({\`a} la \cite{morris2002social}; in \cite{angeletos2006crises}, public information is provided via a centralized financial market rather than peer communication as in our model).}
Finally, nodes are treated like machines rather than ``rational'' participants who operate with incentive considerations, as non-Byzantine nodes are all assumed to willingly follow ``honest'' strategies the protocol stipulates for them. Our focus is on the third key feature.

Specifically, in this paper, we develop an economic framework incorporating the key elements of traditional BFT protocols, while explicitly modeling nodes' incentives. We assume that
(i) non-Byzantine nodes are \textit{rational}, so we explicitly study their incentives when participating in a BFT consensus process;
(ii) non-Byzantine nodes are ambiguity averse, and specifically, \textit{Knightian uncertain} about Byzantine actions; and
(iii) inferences and, thus, decisions are all based on \textit{local} information.
The framework results in a multiple-stage game that features preplay communications: In the first stage, one of the nodes is selected as a ``leader'' and sends a message to other ``backup'' nodes. In the second stage, these backup nodes confirm each other's messages received via peer communication. In the final stage, based on her local knowledge after such communications, each node decides whether to \textit{commit} to her received message, that is, to regard her received message as a consensus value. Consistent with typical practices of BFT protocols, every message contains its sender's signature so nodes cannot impersonate others. Consensus is then defined as an outcome in which all rational nodes commit to the same value; when a node commits, she receives a reward only when consensus is reached --- she incurs a penalty instead when consensus fails. Considering the reward and penalty as an explicit payoff associated with certain outcomes is another point of departure  from traditional BFT models. With ``honest'' nodes following protocol-recommended strategies, traditional BFT protocols have no need for setting such rewards and penalties. These are, however, essential in commit decisions of rational nodes maximizing their expected payoff.

Our model deliberately separates two objects that are often bundled together. The first is the \textit{communication environment}: which local histories can arise when the leader is rational, and which local histories Byzantine nodes can mimic. The second is the \textit{strategic commit decision}: whether a rational node is willing to commit after observing her own local history. To cleanly see their respective roles, we start by first summarizing the communication environment by two exogenous network parameters: the probability $p$ with which the leader's \texttt{message} reaches each backup and the probability $q$ with which a backup's forwarded \texttt{message} reaches each peer. These primitives may reflect message-loss probabilities, bandwidth limits, or other exogenous features of communication reliability.
The strategic analysis then concentrates entirely on the commit decision.

This separation is useful because it removes one familiar explanation for consensus failure: costly communication. In our model, sending and forwarding messages is not privately costly.  Thus, if consensus fails, it is not because rational backups save forwarding costs by withholding messages. It is because local information is not common information: a node that observes evidence consistent with a rational leader must still reason about whether Byzantine nodes could have caused other rational nodes to observe weaker evidence and therefore not commit. The resulting higher-order belief friction is the central mechanism of the paper. Later, we add the communication decision back into the strategy space and show that every equilibrium of the baseline remains an equilibrium of that larger game --- so the two analyses are connected rather than competing.

The max-min utilities embedded in ambiguity aversion accurately capture the essence of decades of research into BFT protocols by computer scientists, which has always focused on ensuring consensus success in every corner case in which Byzantine nodes may behave arbitrarily. Fortunately, this realistic assumption also renders our analysis significantly more tractable: there is no need to characterize the optimal sabotage strategies of Byzantine nodes nor to calculate probabilities --- one simply considers the worst possible outcome. However, if rational nodes instead expect Byzantine adversaries to play a Nash equilibrium (i.e., a Destructive adversary,
formally analyzed in Section \ref{sec:destructive} and Appendix \ref{AppendixSection:Destroying}), the result changes in an interesting way. Unlike under ambiguity aversion, where rational nodes fear arbitrary sabotage and might avoid committing altogether, a Destructive adversary’s predictable strategy may allow rational nodes to hold a more optimistic posterior that the leader is rational (upon observing messages consistent with a rational leader), leading to equilibria with consensus outcomes that would not exist if they were simply ambiguity averse.

We fully characterize all symmetric equilibria within the game for any given communication parameters characterizing probabilities of forwarding and sending messages. First,
there always exists a set of ``gridlock equilibria'' in which nodes discard preplay communications and never commit to new messages. Second, under some conditions there also exist ``equilibria with consensus outcomes'' in which consensus on the message is reached.
In these equilibria with consensus outcomes, each rational node uses information learned from communication to Bayesian-update the posterior probability of the leader being rational or Byzantine. We show that a Byzantine leader, coordinating with other Byzantine backups, may lead a rational node into a ``wrong'' commit decision (that is, committing to a message that does not obtain consensus). Seeing this possibility, rational nodes who are ambiguity averse to Byzantine nodes' strategies prefer not committing when they know the leader is Byzantine. As a result, a rational node commits only if her
communication outcome is consistent with the leader being rational. These equilibria with consensus outcomes exist only when the reward from successfully achieving consensus is sufficiently high compared to the penalty for a wrong commit decision. We characterize conditions on reward and penalty for such equilibria to exist.

Finally, we explain how to interpret the communication parameters. The main analysis characterizes equilibrium commit behavior for a fixed communication environment. We then discuss the extension to endogenous communication. When nodes decide on sending and forwarding probabilities, the commit-stage conditions remain the same, while communication choices feature indifference across wide ranges in the costless continuum benchmark; they require additional
payoff forces---such as costs, penalties, pivotality, or content-dependent incentives---to be
sharply disciplined. This is why the baseline treats sending and forwarding probabilities as communication primitives and focuses on the commit decision.

Our results demonstrate how outcome-dependent payoffs, like the reward and penalty scheme, determine consensus success in a distributed system with rational nodes. In our model, we take the reward and penalty as given, which captures environments in which they are exogenous. Yet, to some extent these values may also be chosen by protocols designers. For example, blockchains typically offer ``reward'' in the form of block reward, which can only be realized when consensus succeeds.\footnote{A node can only ``cash out'' her reward if other nodes agree that she controls these coins.} At the same time, they impose penalties or other economic losses on nodes whose commit decisions are not ultimately coordinated with the rest of the system. We interpret the commitment cost in reduced-form terms: it is the private loss from committing to a \texttt{message} that is not ultimately agreed upon. We also allow consensus failure itself to impose a common loss on all rational nodes, for instance through delay, stalled ledger updates, or loss of system value; this common failure cost cancels from the continuum commit decision but matters in the finite-node benchmark.
In these cases, our results also provide guidance on how to set the reward level as an integral part of the blockchain design. For example, a protocol designer should choose reward to be high enough to ensure existence of an equilibrium with consensus outcome, but  even higher reward creates additional equilibria, which may not be desirable.

In sum, inspired by widely used BFT consensus protocols in the computer science literature and yet explicitly addressing incentive considerations, this paper develops an economic framework for analyzing BFT consensus protocols in strategic settings as seen in many new blockchain applications.
A key departure of our analysis from the mainstream computer science literature is introduction of rational non-Byzantine nodes and incorporation of payoffs, as we show that the existence and structure of (multiple) equilibria depend on the payoffs the nodes receive when the consensus is reached or not.
Besides offering guidance to blockchain protocol designers to set appropriate incentives for participants in consensus processes, we hope our framework also lays the foundation for more research on connecting game theoretical modeling and distributed consensus.

\paragraph{Our contribution}

Our contribution is multifold. First, we capture what computer scientists mean by ``Byzantine fault tolerant'' using a framework familiar to economists. Since the classic paper \cite{lamport1982byzantine} on Byzantine generals problem, the computer science literature has focused heavily on the consensus formation against the worst case scenarios and we show that this focus can be understood through the lens of ambiguity aversion toward Byzantine nodes' arbitrary actions. While BFT is well-established in computer science and ambiguity aversion is a common concept in economics, linking these two concepts is a novel contribution to both fields.

Second, we highlight how local information and higher-order beliefs shape equilibrium outcomes in decentralized consensus protocols; as far as we know, we are the first in the economics literature to analyze this mechanism rigorously. Unlike settings where nodes share common information, nodes in decentralized systems face uncertainty about the messages that others receive, especially when a Byzantine leader may send different messages to different nodes. This creates a ``contagion'' effect --- formalized in Proposition~\ref{coro:E=S} --- where a rational node receiving a low measure of messages deems it possible that  other rational nodes received an even lower measure of messages, leading to `no commit' decision of the rational node in question. Such negative beliefs can then further spread over higher-order beliefs and eventually lead to consensus failure. Our approach emphasizes that ambiguity aversion plays a key role --- nodes act based on worst-case scenarios rather than precise probabilities, aligning with the robustness focus in Byzantine fault tolerance research. By linking these concepts, our framework reveals how information frictions and strategic uncertainty affect consensus, offering novel insights for both the economics literature and practical blockchain design.

Finally, our theoretical framework offers practical guidance for blockchain design. In particular, we highlight the presence of consensus failure as an equilibrium outcome and underscore the importance of ensuring that rewards are sufficiently high to make consensus success a viable equilibrium.

\paragraph{Related Literature.}

Studies of Byzantine fault tolerant consensus mechanisms start with \cite{lamport1982byzantine}, who formulated the Byzantine generals problem and showed that consensus is possible.
\cite{dolev1983authenticated} also lay the foundation for various concepts involved in Byzantine fault tolerant protocols.
\cite{castro1999practical} further streamline the consensus algorithm to develop a practical Byzantine fault tolerant (PBFT) protocol. More recent developments in BFT protocols include \cite{buterin2017casper}, \cite{buchman2016tendermint}, \cite{pass2018thunderella}, \cite{yin2018hotstuff}, etc. See \cite{shi2020foundations} for a summary.
While this literature develops algorithms for achieving consensus in the presence of Byzantine faulty nodes, it does so by assuming that the nonfaulty nodes are ``honest,'' i.e., follow the prescribed protocol without incentive considerations.\footnote{There are attempts in the computer science literature to bring rationality into BFT analysis, see \cite{abraham2011distributed} for a review. These papers take a mechanism design perspective and check whether certain centralized systems can be decentralized. However, they do not characterize all possible equilibria as we do here.}

In contrast, an emerging literature in economics concerns whether the nonfaulty nodes would find it optimal to follow prescribed protocols, and recognizes that they can deviate from prescribed protocols if they find it beneficial. That is, the nonfaulty nodes are ``rational'' rather than ``honest.'' While incentives in consensus formation have been studied quite extensively in the context of permissionless proof-of-work (PoW) protocols including Bitcoin (e.g., \cite{kroll2013economics}, \cite{kiayias2016blockchain}, \cite{budish2018economic}, \cite{biais2019blockchains}, \cite{leshno2019bitcoin},
\cite{hinzen2022bitcoin},
\cite{cong2021decentralized}, \cite{gans2024zero}),
and similarly in other permissionless consensus protocols such as proof of stake (e.g, \cite{gans2019more}, \cite{john2020economic,john2021equilibrium}, \cite{saleh2021blockchain}, \cite{rocsu2021evolution}, and \cite{10.1145/3543873.3587555}),
such studies in BFT protocols are more scarce.\footnote{For other works in economics that study the broader implications of blockchain technology, see \cite{abadi2018blockchain}, \cite{cong2019blockchain}, \cite{BakosHalaburda2022Tokens}, \cite{li2018digital}, and \cite{halaburda2022beyond}, among others. See \cite{halaburda2020microeconomics} for an overview of this literature.}

A prominent example of incentive analysis in BFT protocols is \cite{amoussou2024committee}. The authors recognize that non-Byzantine nodes do not need to follow the protocol if they do not find it beneficial. Specifically, it is costly for nodes to check the validity of the proposed message and send the confirmation to other nodes.\footnote{Motivating deviations from protocol prescriptions by operational costs has also been used in the computer science literature, see e.g. the BAR model (\cite{aiyer2005bar} and \cite{clement2008bar}).}
They benefit when the consensus is reached, i.e., when a sufficiently large fraction of nodes vote in favor of the message. This combination creates free-riding incentives and a coordination problem, which results in a possible equilibrium where no node takes action, and thus the messages are not added to the ledger.

Compared to \cite{amoussou2024committee}, our paper shares two common elements: (i) both papers relax the ``honesty'' assumption in BFT protocols by taking a game-theoretic approach and accommodate validators' strategic incentives, and (ii) both feature complementarity in consensus formation, as the payoff from committing for each validator is higher when others also commit. The main difference is the friction. In \cite{amoussou2024committee}, costly validation and communication create free-riding incentives. In our model, we abstract away from that moral-hazard channel and show that a different friction remains: rational nodes must commit based on local message histories that need not be common information.

This distinction is fundamental. Even without costly communication or validation, nodes in a decentralized system face uncertainty about the messages other nodes received, because Byzantine nodes may direct messages and confirmations differently to different rational nodes.\footnote{Focusing on the moral-hazard channel,
\cite{amoussou2024committee} abstract from the
local-information friction. In that paper, the nodes
start with the same information set and know that
other rational nodes face the same information set
when making a decision. A node who received a message
from the leader knows that all other rational nodes
also received that message from the leader, even if
the leader is Byzantine.} This local-information friction is central to Byzantine fault tolerant consensus mechanisms (e.g., \cite{lamport1982byzantine}) and echoes higher-order belief reasoning in the global-games literature (e.g., \cite{carlsson1993global}). Ambiguity aversion captures the robustness logic emphasized in the BFT literature: rational nodes evaluate their commit decisions against worst-case Byzantine behavior.

\cite{auer2021permissioned} consider a voting-based consensus system in the context of permissioned distributed ledgers. Costly message verification and sending also lead to coordination and free-riding problems, which can be solved if the nodes are sufficiently compensated. While in the classical BFT formulation some nodes are Byzantine, in \cite{auer2021permissioned} all nodes are rational, but they can be bribed to introduce false messages. \cite{auer2021permissioned} derive conditions under which nodes follow the protocol rather than take the bribe.
Focusing on the cost to validate and send messages, \cite{auer2021permissioned} implicitly assume a voting machine which aggregates the votes in a centralized way and determines ``consensus.'' Instead, we abstract away from the validation cost but focus on the role of communication and ``local'' information, which is essential to any distributed system.\footnote{This differentiates our paper from \cite{auer2021permissioned} who use the global games technique to solve for the unique equilibrium in a setting with strategic complementarity among validators. This is because the potential heterogeneity in that paper is on validation costs (which is exogenous) but not the number of messages received by other validators (which is endogenous).}

Outside of the consensus game within a committee once it has been formed, \cite{benhaim2023scaling} look at the committee formation process and provide an interesting connection between voting and BFT mechanisms in the context of delegated proof-of-stake mechanism. The participants who own the stake in the blockchain do not directly participate in the validation of the blocks. Instead, the blocks are validated by a committee of {\it block producers} via BFT mechanisms, and the stakeholders vote on which of the block producers will be on the committee, utilizing their private information about each block producer's type. The block producers can be either honest or malicious, but the stakeholders are rational and strategic in their voting. \cite{benhaim2023scaling} study optimal voting strategies where the stakeholder's objective is to select a committee that is composed of at least two-thirds honest block producers. They show that even with little private information, stakeholders can still elect robust committees. Our analysis, however, is rather concerned with what happens after the committee is set, if we relax the assumption that some block producers always follow the protocol.

Finally, our model also relates to a large literature in economics that study games with preplay communication. Examples include
\cite{forges1990equilibria}, \cite{barany1992fair}, \cite{ben2003cheap}, \cite{gerardi2004unmediated},
\cite{renault2014secure},
\cite{renou2012mechanism},
and \cite{rivera2018incentives}.

\section{The Model} \label{section:model}
This section lays out the model ingredients and formalizes our equilibrium concept.

\subsection{Sequence of Moves} \label{section:timeline}

We study a \textit{consensus game} among a measure of $n$ computer nodes with the following sequence of moves:\footnote{We use the continuum setup to make the
local-information and higher-order-belief mechanism
transparent. Some large-scale consensus protocols,
such as Ethereum (with more than one million validators
at the time of writing), lend support to the practical
relevance of this approximation. A finite-node benchmark
in Appendix~\ref{sec:finite} shows which parts of the
argument rely on atomistic non-pivotality and which carry
over when individual nodes can be pivotal.}
First, nature arbitrarily selects one node as the \textit{leader}, and designates all other nodes as \textit{backups}. The leader then \textit{sends} a $\texttt{message}$ to backups; if the leader is rational, her $\texttt{message}$ reaches each backup independently with probability $p$. The content of $\texttt{message}$ is application specific. For example, in the original Byzantine generals problem (\cite{lamport1982byzantine}), $\texttt{message}$ can be interpreted as ``leader orders to attack,'' while in the context of a transaction ledger, $\texttt{message}$ can be interpreted as a set of new transactions to be added to the ledger. Following the tradition of BFT protocols, every $\texttt{message}$ from the leader contains a digital signature that others cannot forge. A (Byzantine) leader may send $\texttt{message}$ to some backups but not others.

Each rational backup who receives $\texttt{message}$ then  \textit{forwards} it to her peers, and each forwarded $\texttt{message}$ reaches each other node independently with probability $q$,\footnote{In practice, only some digest of the $\texttt{message}$ (e.g., a cryptographic hash) is forwarded to make the protocol lightweight. We adopt this convention as well throughout the paper.}
while a backup not receiving $\texttt{message}$ does nothing. Because of the leader's digital signature, in the forwarding stage, a backup cannot fabricate a message that is different from what she has received from the leader, or make up one if she did not receive any in the first place.
Each forwarded $\texttt{message}$ also contains the forwarding backup's digital signature, so for any given backup~$i$, no other nodes can impersonate~$i$ and forward \texttt{messages} on $i$'s behalf.

Throughout the main analysis, the two parameters $p\in(0,1]$ and $q\in(0,1]$ are \textit{exogenous} primitives of the communication environment, rather than choices of the rational nodes. They may reflect message-loss probabilities, randomized gossip rules, or other exogenous features of network transmission reliability. Byzantine nodes, however, are not bound by $p$ and $q$: following the tradition of the BFT literature, they may adopt arbitrary feasible communication patterns, including sending or withholding $\texttt{messages}$ to any subset of nodes. Thus, $p$ and $q$ determine which local information is consistent with a rational leader, while Byzantine strategy profiles determine what other local information can be generated adversarially. Later, we study an extended game in which rational nodes choose their sending and forwarding probabilities, and show that every equilibrium of the baseline model remains an equilibrium there; hence, treating $p$ and $q$ as exogenous involves no loss for the commit-stage analysis that is our focus.\footnote{
Rational nodes in our model rely on aggregate count of forwarded messages, $k$. Moreover, communication is assumed to be symmetric. Identity-dependent forwarding and eclipse-style attacks by rational nodes --- in which messages
are withheld from a targeted set of nodes --- are therefore outside
our model.}

We assume that rational backups always check the validity of the $\texttt{message}$ received from the leader (e.g., ensuring the leader's signature is valid and the transactions contained in the $\texttt{message}$ have sound logic – for example in the context of a blockchain, sound logic requires spending no more than the amount previously received). Rational backups would then always discard invalid $\texttt{messages}$, viewing such situations as having no $\texttt{message}$ received. Therefore, if a Byzantine node tries to impersonate a non-Byzantine leader and broadcast a $\texttt{message}$ when he is not actually selected as leader, all receiving parties can immediately tell that the signature does not match and can immediately discard the fabricated $\texttt{message}$. The same applies to fabricated $\texttt{messages}$ that contain unsound logic.
Such a treatment builds on the assumption that checking involves no cost.
For a thorough economic analysis when checking involves significant cost, see \cite{amoussou2024committee}.

\begin{figure}\centering
	\caption{Sequence of moves in the consensus game \label{fig:timeline}} \medskip
 \medskip
        \includegraphics[width=.9\textwidth]{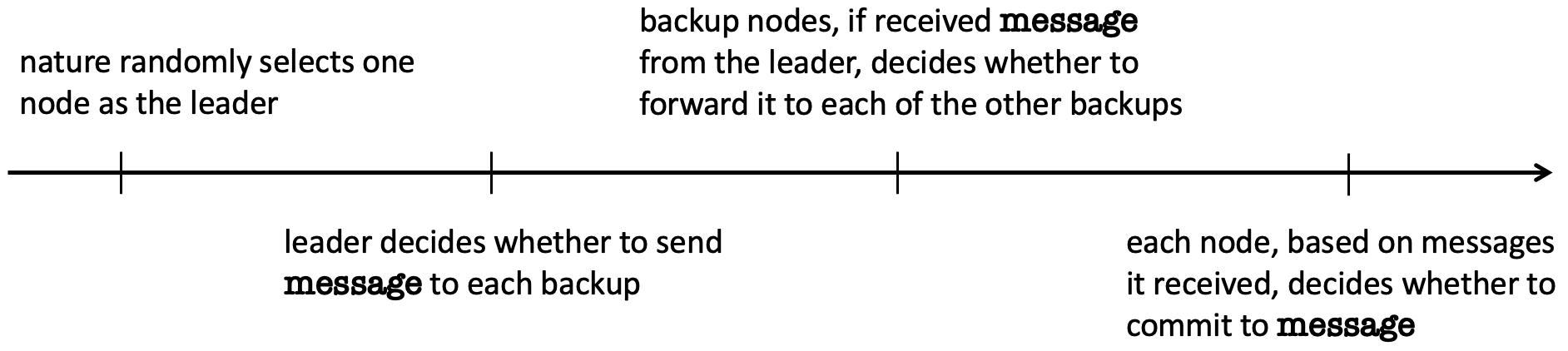}
\end{figure}

After the previous steps, each node decides whether to \textit{commit} to $\texttt{message}$ based on her local information.  A commit decision can be interpreted as taking a certain application-specific action. For example, in the original Byzantine generals problem, committing to $\texttt{message}$ can be interpreted as ``attacking,'' while in the context of a transaction ledger (or more generally, any state machine replication problem, e.g., \cite{castro1999practical}), a node's commit decision can be interpreted as adding the transactions in $\texttt{message}$ to her own local ledger (or updating her local database). We will be studying the second context, so that a node that has received no \texttt{messages} cannot commit. Note that this is different from a traditional coordination game (e.g., the traditional Byzantine generals problem and the email game in \cite{rubinstein1989electronic}), in which agents' action spaces are not affected by their information.
Figure~\ref{fig:timeline} draws the sequence of moves in the consensus game.

\subsection{Agents} \label{section:agents}

There are a measure of $n$ nodes in the system; we explain the role of the ``continuum'' toward the end of Section \ref{sub:preferences}. Following the literature on BFT protocols, we differentiate between two types of nodes. First, there exists a measure $f$ of \textit{Byzantine} (faulty) nodes, who may together have an ``arbitrary'' strategy profile denoted by $B$ that describes all Byzantine nodes' sending, forwarding, and committing decisions. The set of all feasible Byzantine strategy profiles is denoted $\mathcal{B}$.

Second, the remaining measure $n-f$ of nodes are non-Byzantine. In traditional Byzantine fault tolerance protocols, these nodes are often called {\em honest} as they are assumed to loyally follow the strategies prescribed by the protocol. A key contribution of our study is to relax this ``honesty'' assumption so that non-Byzantine nodes will behave according to certain well-defined preferences rather than blindly follow protocol prescriptions. Hence, in the rest of the paper, we refer to these non-Byzantine nodes as \textit{rational} nodes. Section~\ref{sub:consensus} first gives a formal definition of \textit{consensus}, based on which Section \ref{sub:preferences}  provides more details about these rational nodes' preferences.

\subsection{Consensus} \label{sub:consensus}

\textit{Consensus} is a central concept in the proper functioning of distributed systems. We use the term at the outcome level.

\begin{definition}[Consensus outcome]\label{def:consensus}
A consensus outcome on \textup{$\texttt{message}$} succeeds, or is reached, if and only if almost all rational nodes (a measure $n-f$) commit to \textup{$\texttt{message}$}. Otherwise, consensus fails.
\end{definition}

Definition~\ref{def:consensus} describes an outcome of the game, not a computer-science consensus protocol. For example, in the original Byzantine generals problem, a consensus outcome on \texttt{message} means that almost all rational nodes commit to \texttt{message}. In the context of transaction ledgers, it means that almost all rational nodes update their local ledgers to include \texttt{message}. Consensus must be reached via the peer communications described above because there is no centralized reference point coordinating nodes' local ledgers.

This outcome-level definition is not the same as the computer-science definition of a BFT consensus protocol. A CS consensus protocol (see for example \cite{castro1999practical} as well as textbook treatment as in \cite{shi2020foundations}) is a rule system under which safety, validity, and liveness hold across admissible executions.\footnote{Safety means that no conflicting messages should all reach consensus. Liveness means that all non-Byzantine nodes will eventually commit. And validity means that if the leader is non-Byzantine and broadcasts a specific \texttt{message}, then the consensus must reach on the very same \texttt{message} rather than anything else. Note that validity is not about the content of the block being correct -- we have assumed that invalid messages will be immediately discarded by non-Byzantine nodes and effectively never enter the consensus formation process.} In our model, rational nodes choose equilibrium strategies. For a fixed vector of primitives and a fixed equilibrium strategy profile, agreement may obtain on the rational-leader path but fail after Byzantine-leader histories. Thus we study equilibria that can generate consensus outcomes, rather than protocols that guarantee CS-style consensus in every execution --- independently of whether the leader is rational or Byzantine. In our one-view model, a Byzantine leader can always prevent a consensus outcome by withholding a valid proposal or by generating local histories that do not give all rational nodes sufficient information to commit. This is why we use the terminology ``equilibrium with a consensus outcome'' rather than ``consensus equilibrium.''

\subsection{{Action Space and} Payoffs}\label{sub:preferences}

Traditional BFT protocols prescribe strategies so that an ``honest'' node only commits to $\texttt{message}$ when she knows that other honest nodes also do. To capture such behaviors, we construct rational nodes' preferences so that they prefer committing to $\texttt{message}$ if and only if they believe it would reach consensus. We thus assign the following utilities:
When a rational node commits to $\texttt{message}$, she receives a positive reward $R>0$ if consensus succeeds and a private penalty $c>0$ if consensus fails.\footnote{We will see later that only the rewards to backups enter into subsequent analysis, so we can interpret $R$ as rewards to backups only while accommodating a different reward $R_L$ to the leader, as is commonly observed in practice.
}
In addition, \textit{all} rational nodes --- regardless of whether they commit --- bear a common cost $\epsilon \geq 0$ when consensus fails. Hence, a rational node who does not commit gets $0$ if consensus succeeds and $-\epsilon$ if consensus fails. This utility specification is illustrated as follows:
\begin{center}
	\hspace{-2cm}
	\begin{tabular}{r|c|c|}
		\multicolumn{1}{c}{} & \multicolumn{2}{c}{\text{If consensus on }$\texttt{message}$} \\
		\multicolumn{1}{c}{} & \multicolumn{1}{c}{\text{succeeds}}  & \multicolumn{1}{c}{\text{fails}}  \\ \cline{2-3}
		\text{Commit to }$\texttt{message}$        & $R>0$ & $-c-\epsilon<0$ \\ \cline{2-3}
		\text{Not commit to }$\texttt{message}$ & $0$ & $-\epsilon\leq 0$  \\ \cline{2-3}
		\multicolumn{3}{c}{}
	\end{tabular}
\end{center}

   The two cost parameters capture conceptually distinct penalties, and it is useful to keep them apart. The \textit{common} failure cost $\epsilon\geq0$ captures, for example, the drop in the value of staked assets when the chain halts, or more broadly the opportunity cost of stakes locked on a chain that fails to make progress. It turns out, however, that in the continuum baseline \(\epsilon\) does not enter the individual
commit-versus-not-commit incentive constraint. A single atomistic node cannot change
whether almost all rational nodes commit, so the common failure cost is paid in the same
failure histories regardless of that node's own commit decision. For this reason, the main
continuum conditions below are written in terms of \(R\) and \(c\).\footnote{The common failure
cost reappears in the finite-node benchmark in Appendix~\ref{sec:finite}, where an individual node can be pivotal; there $\epsilon$ strengthens the incentive to commit.}

The \textit{incremental} commitment cost $c>0$ is borne specifically by a node that commits to a $\texttt{message}$ which is not ultimately agreed upon. The cost \(c\) is a reduced-form private loss from acting on a message that does not
become the common message of the system. In blockchain applications, such a loss may
include rollback and reconciliation costs, client-service or reputational costs, operational
costs of being on the minority side of a fork, or other application-specific losses from
committing before agreement is reached.\footnote{These losses are most natural for nodes whose local commitment is used operationally by customers or downstream systems, such as exchanges, custodians, RPC providers, bridges, or professional validators. For example, suppose an exchange treats its local commit decision as sufficient to credit a customer account for an incoming transfer. If the message does not become the common state of the ledger, the exchange may have to reverse the credit, reconcile its internal records, delay withdrawals, compensate the customer, or bear customer-service and reputational costs. }

The role of \(c\) is to make commitment risky when consensus may fail. To see this,
let \(\pi\) denote the relevant probability that consensus
succeeds if the node commits, given the other rational nodes' strategies.  The payoff gain from committing rather than not committing is therefore
\[
    \Delta
    =
    \underbrace{\pi\ R - (1-\pi)(c+\epsilon)}_{\text{exp payoff from Commit}}-\underbrace{(-(1-\pi)\epsilon)}_{\text{exp payoff from Not Commit}}=\pi\ R - (1-\pi)c.
\]
Thus, a larger \(c\) makes a node less willing to commit. The formula also illustrates how $\epsilon$ cancels out in the individual commit versus not commit decision.

If \(c=0\), the downside from a failed commitment disappears and the commitment
constraint is relaxed.\footnote{This case is related to the
``nothing-at-stake'' intuition in proof-of-stake discussions, where validators may have little private downside
from supporting a branch that ultimately does not become canonical. Our model does not
study the full nothing-at-stake problem, which would require multiple competing messages
or forks and the possibility of supporting more than one of them. Instead, \(c=0\) captures
the narrower payoff feature that failed commitment is not privately punished.} This expands the parameter region in which an equilibrium with a
consensus outcome exists. It does not, however, eliminate the gridlock equilibrium: if all
other rational nodes are expected not to commit, an atomistic node cannot create consensus
by committing alone.

{The utility specification is motivated by the observation from traditional BFT literature, where non-Byzantine nodes do not want to commit if others do not (as otherwise it would lead to a safety violation), while they also do want to commit if others do commit (as otherwise it would lead to a liveness failure). To internalize these requirements in utility functions, it would effectively become gaining positive utilities when committing to \texttt{message} that would reach consensus, and negative utilities when committing to  \texttt{message} that would eventually fail to reach consensus (that is, contributing to a safety failure).}\footnote{The utility specifications here also assume that the BFT protocol operates within a well-designed incentive system, as otherwise rational nodes may be ``bribed'' into some alternative utility specifications. Indeed, if a briber has enough to gain from corrupting rational nodes, he will always try to do so. In practice, the incentive constraints for rational nodes to not take bribes and ``break bad'' is by wrapping another incentive layer outside of the Byzantine fault tolerance protocol. For example, in Ethereum, this is done by the “slashing” mechanism associated with “proof-of-stake,” that is, a node must put down some collateral before being able to participate in the consensus process, and if he is caught disrupting consensus, some or all of its stakes will be confiscated, or “slashed.” By requiring an adequate staking level and severe enough slashing, Ethereum aims to achieve so-called economic finality (including accountable safety), see for example  \href{https://medium.com/@VitalikButerin/minimal-slashing-conditions-20f0b500fc6c}{https://medium.com/@VitalikButerin/minimal-slashing-conditions-20f0b500fc6c}. We note that the design of such incentives is largely outside of the BFT protocol itself (as is in the case of Ethereum, whose BFT protocol operates under the assumption that economic finality, including the incentive compatibility of not taking bribes, is ensured. Then the slashing requirements for such assurance are then determined separately). For economic analysis on such incentive systems around BFT protocols, see for example \cite{benhaim2023scaling} and \cite{li2023security}.}

Formally, in the baseline model with exogenous communication parameters $(p,q)$, a rational node $i$'s action is her commit decision $a_i = C_{i}\in \mathcal{A} \equiv \{\text{commit}, \text{not commit}\}$. Here, the exogenous parameter $p\in(0,1]$ indicates that a rational leader's \texttt{message} reaches each backup with i.i.d. probability $p$, and $q\in(0,1]$ indicates that each rational backup's forwarded \texttt{message} (if she received one) reaches each other peer node with i.i.d. probability $q$. We invoke the law of large numbers; this implies that a rational leader's message reaches a fraction $p$ of backups, and each rational backup who received the message has her forwarded message reach a fraction $q$ of other peer backup nodes. Later (in Section~\ref{section:endogenous.main} and Appendix \ref{section:endogenous}), we extend the action space to $\mathcal{A}^{ext} \equiv [0,1]^2\times\{\text{commit}, \text{not commit}\}$, in which each rational node also chooses her own sending probability $p_i$ (as a leader) and forwarding probability $q_i$ (as a backup).

Then, for a given action profile $A_{-i}\equiv \{a_j\}_{j \neq i}$ of other rational nodes and Byzantine nodes' strategy profile $B$, a rational node $i$'s utility in the consensus game is given by:
\begin{equation}\label{eq:utility}
u_i(a_i,A_{-i}) =
\mathbbm{1}_{\text{commit}\in a_i} \cdot \left( \mathbbm{1}_{|j:\text{commit}\not\in a_j|=0} \cdot R + \mathbbm{1}_{|j:\text{commit}\not\in a_j|>0} \cdot (-c) \right) - \mathbbm{1}_{|j:\text{commit}\not\in a_j|>0} \cdot \epsilon,
\end{equation}
where the term ``commit $\in a_i$'' denotes that node $i$ commits to $\texttt{message}$, and $|j:\text{commit}\not\in a_j|$ denotes the measure of rational nodes who do not commit.

According to the utility specification in~\eqref{eq:utility}, a rational node who commits is rewarded if all her rational peers commit and is penalized otherwise; in addition, every rational node bears the common cost $\epsilon$ whenever consensus fails. Thus, our game resembles a standard coordination game.
On the other hand, since only committing actions but no sending/forwarding actions directly enter utilities, the game also has a ``cheap talk'' flavor {\`a} la \cite{crawfordSobel1982strategic}. Unlike cheap-talk games, however, available committing actions depend on the communication stage, as a node cannot commit if she never receives any \texttt{message}.

With the communication environment fixed by $(p,q)$, the strategic content of the game is concentrated in the commit decision, which is exactly where explicit payoffs and incentives matter: committing carries a clear reward when consensus succeeds and a clear penalty when it fails. This focus is not restrictive. As we show later in Section~\ref{section:endogenous.main} and Appendix \ref{section:endogenous}, when sending and forwarding probabilities are added back into the strategy space, $i$'s sending strategy as a leader and forwarding strategy as a backup receiving $\texttt{message}$ do not directly affect $i$'s utility as specified in~\eqref{eq:utility}, and with a continuum of nodes, each single (zero-measure) backup's forwarding strategy does not affect other rational nodes' information sets, and thus their equilibrium actions.
As a result, every equilibrium of the baseline model with exogenous $(p,q)$ remains an equilibrium of the extended game, and the commit-stage analysis below carries over verbatim.

\subsection{Ambiguity Aversion toward Byzantine Strategies}

Our game is one with imperfect information as each node acts upon her local information set after communications. We thus incorporate Byzantine behaviors into the well-established solution concept of perfect Bayesian equilibrium (PBE). Recall that a PBE specifies a set of strategies and beliefs that satisfy (i) sequential rationality, i.e., a rational node's strategy maximizes her expected utility given her belief at every information set, and (ii) belief consistency, i.e., a node's belief follows Bayesian updating at every information set.
The presence of Byzantine nodes who may take arbitrary actions, however, complicates both requirements. Regarding sequential rationality, the issue is how to set expectation for Byzantine node's uncertain actions. Regarding belief consistency, the issue is how to Bayesian update from a Byzantine node's uncertain actions. To address both challenges, we
follow the ambiguity-aversion literature (\cite{gilboa1993updating}, \cite{epstein2003recursive},
\cite{siniscalchi2011dynamic}, \cite{hanany2020incomplete}, etc. See \cite{machina2014ambiguity} for a review.) and adopt a multiprior framework in which
rational nodes are Knightian uncertain about all Byzantine nodes' strategy profile and have max-min utilities over them, while having expected utilities over the state of nature.
Our modelling approach is similar to \cite{eliaz2002fault} and also relates to the literature on robust mechanism design (e.g., \cite{bergemann2005robust}).

Formally, a rational node $i$ who is ambiguity averse towards Byzantine strategies in $\mathcal{B}$ chooses action $a_i\in\mathcal{A}$ to maximize
\begin{equation}
\label{eq:epsilon_contamination_def}
\min_{B\in\mathcal{B}} \mathbb{E}_i[u_i(a_i,A_{-i}) | B ].
\end{equation}
where $\mathbb{E}_i[\cdot]$ indicates the expectation conditional on node-$i$'s local information.
The Byzantine nodes' strategy profile $B$ specifies the actions of a Byzantine leader (if the leader happens to be Byzantine) as well as how Byzantine backups forward the leader's \texttt{message}, contingent on whether the leader is Byzantine or not. In the computer science tradition, Byzantine nodes are assumed to be able to perfectly coordinate.\footnote{One variant in the computer science literature is \cite{groce2012byzantine}, who studies consensus among honest nodes and rational adversaries, and thus assumes away Byzantine behaviors.}
With rational nodes being ambiguity-averse toward Byzantine nodes' strategies, our setting accommodates the possibility of coordinated Byzantine nodes, but does not necessarily assume so.  This is because rational nodes max-min over all possible $B$'s in $\mathcal{B}$, which includes the strategies where the Byzantine nodes coordinate.
\subsection{Equilibrium Definition}

A PBE given exogenous communication parameters $p$ and $q$ in our setup is defined over every rational node $i$'s commit strategy $\tilde{C}_i$, where
$\tilde{C}_i:\{0,1\}\times[0,n] \rightarrow \{\text{commit, not commit}\}$ denotes node $i$'s commit strategy when being a backup: It maps from a specific information set $I_i \equiv \{z,k\}$ to a decision of whether to commit or not, where $z\in\{0,1\}$ represents whether \texttt{message} is received from the leader ($z\!=\!1$) or not ($z\!=\!0$) and
	$k\in[0,n]$ denotes the measure of \texttt{messages} collected from communications. Note that a backup would only be able to commit $\texttt{message}$ if $k>0$.

We focus on symmetric perfect Bayesian equilibria, where ``symmetry'' requires every \textit{rational} node to follow the same strategy (while Byzantine nodes may have arbitrary strategy profiles). Hence, we can define a symmetric perfect Bayesian equilibrium in our setup as follows:

\begin{definition}[Symmetric perfect Bayesian equilibrium given $(p,q)$] \label{def:eqm}
	Fix exogenous communication parameters $p\in(0,1]$ and $q\in(0,1]$. A symmetric equilibrium given $(p,q)$ consists of a profile of rational nodes' commit strategies $\{\tilde{C}_i^*\}_{i}$ and beliefs over whether the leader is Byzantine or not, so that $\forall i$,
    $\tilde{C}_i^*=\tilde{C}$ where
 a rational node commits to \textup{$\texttt{message}$} if and only if she receives
		\begin{enumerate}
			\item  $k\in\mathcal{E}^1\subseteq [0,n]$ \textup{$\texttt{messages}$}, with one from the leader, or
			\item $k\in\mathcal{E}^0\subseteq [0,n]$ \textup{$\texttt{messages}$}, and none of which is from the leader,
		\end{enumerate}

		that is, $\tilde{C}(z,k) = \left\{\begin{array}{lc}
		\text{commit}, & \text{if }k\in\mathcal{E}^z \\
		\text{not commit}, & \text{if } k\not\in\mathcal{E}^z
		\end{array} \right. \quad \text{ for } z \in\{0,1\}.$

	Given other rational nodes' equilibrium commit strategies $\tilde{C}^{*}_{-i} \equiv \{\tilde{C}^{*}_j\}_{j \neq i}$\,,
strategy	$\tilde{C}_i^*$ maximizes $i$'s multiprior expected utility
	\begin{equation}
	\label{epsilon_contamination_in_equilibrium}
	a_i^* \in \mathop{\arg\max}_{a_i\in\mathcal{A}} \,\mathbb{E}\left\{ \min_{B\in\mathcal{B}} \mathbb{E}[u_i(a_i,\tilde{C}^{*}_{-i})|B, I_i]\right\},
	\end{equation}
	where the expected utility is based on $i$'s belief over whether the leader is Byzantine as well as the realizations of other rational nodes' commit decisions (induced by $\tilde{C}^{*}_{-i}$ together with the communication parameters $p$ and $q$) consistent with Bayesian updating given any Byzantine strategy profile~$B$.\footnote{For strategies $B$ that are ``inconsistent'' with $I_i$, i.e., $\mathbb{P}(B|I_i)=0$, we follow the convention of $\mathbb{E}[u_i(a_i,\tilde{C}^{*}_{-i})|B, I_i]=+\infty$.}
\end{definition}

Condition \eqref{epsilon_contamination_in_equilibrium} requires node $i$'s commit decision $\tilde{C}(I_i)$ to be optimal at every information set~$I_i$.
{The communication parameters $p$ and $q$, which respectively represent the probability that the leader's \texttt{message} reaches each backup and the probability that a backup's forwarded \texttt{message} reaches each peer, can also be alternatively interpreted as each \texttt{message} being delivered only to a random subset of recipients (of measure $p$  or $q$, respectively) --- for instance, because of message losses or randomized gossip rules in the underlying network layer.}

The key to solving the equilibria is to characterize two sets $\mathcal{E}^1$ and $\mathcal{E}^0$, i.e., the measures of \texttt{messages} that convince the rational node to commit.
Thus characterizing $\mathcal{E}^1$ and $\mathcal{E}^0$ fully defines the commit strategy $\tilde{C}$ given the commit-stage information set. Here we have used ``symmetry'' so the identities of forwarders do not matter. Naturally, the node's commit decision depends on whether she has received the \texttt{message} from the leader, as this fact carries information about whether the leader is Byzantine or not.

Throughout the paper we keep most of the proofs in the main text; these proofs are intuitive logical extensions of a sequence of key lemmas, whose full technical proofs are available in the Appendix.

\section{Characterizing Sets $\mathcal{E}^0$ and $\mathcal{E}^1$ in Equilibria} \label{section:eqm1}

Denote $\mathcal{E} \equiv \mathcal{E}^0 \cup \mathcal{E}^1$.
For any $p$ and $q$, it is easily verified that there always exist gridlock equilibria where $\mathcal{E} = \emptyset$, i.e.,  rational nodes choose to not commit to $\texttt{message}$, regardless of what happens during the communication stage. However, we are more interested in the existence of equilibria with consensus outcomes.
Hence, this section characterizes the set $\mathcal{E}$ in any symmetric equilibrium with a consensus outcome, for the given exogenous pair $(p, q)$. For clarity of exposition, our main analysis focuses on $p\in(0,1)$ and $q\in(0,1]$. While the definitions in Section~\ref{section:model} allow for the endpoint $p=1$, we discuss this case only after the Theorem~\ref{maintheorem}, as it is qualitatively different.\footnote{Section \ref{section:discussion_implications} below also gives a brief comment on $q\!=\!0$ when discussing the role of peer communication, and Appendix~\ref{sec:p=0} shows that for $p\!=\!0$ no equilibrium with a consensus outcome exists.}

Throughout this section and the next, we set the common failure cost $\epsilon$ to zero to economize on notation. As Remark \ref{remark:epsilon} verifies, this is without loss of generality in the continuum: an atomistic node's own commit decision never changes whether consensus succeeds, so $\epsilon$ is paid by committers and non-committers in exactly the same failure states and cancels from every commit-versus-not-commit comparison.

Since in any equilibrium with given $(p,q)$, a backup can receive at most $(n-f)q + f$ $\texttt{messages}$,\footnote{This case occurs when the leader (a Byzantine one when $p<1$) sends $\texttt{message}$ to everyone and all Byzantine backups forward $\texttt{message}$ to everyone. Byzantine nodes however cannot make rational backups forward \texttt{message} more often than $q$.
}
without loss of generality, we assume that a rational node with an off-equilibrium  $k>(n-f)q + f$ believes that no other nodes commit and thus does not commit either.\footnote{Recall that a PBE does not restrict beliefs on off-equilibrium paths.}

\subsection{Utility and Information Sets of Rational Nodes}\label{sub:utility}
Based on the formulation in \eqref{eq:epsilon_contamination_def}, we study a rational backup $i$'s optimal decision by analyzing her payoff from either committing to $\texttt{message}$ or not, in which a key step in our derivation is to analyze backup's Bayesian updating in the multiprior framework.

\paragraph{Utility under Ambiguity Aversion}

We separate the event in which the leader is rational, which we denote as $\mathcal{R}$, from the event in which the leader is Byzantine, which we denote as $\overline{\mathcal{R}}$.

Given the communication parameters $p$ and $q$,
other rational nodes' equilibrium strategy profile
$A^{*}_{-i}$ (characterized by $\mathcal{E}^0$ and
$\mathcal{E}^1$), and $i$'s information set $I_i$,
by \eqref{eq:epsilon_contamination_def} the rational
backup $i$'s utility from committing to
$\texttt{message}$ is:
\begin{equation}\label{formulation}
\min_{B\in\mathcal{B}} \mathbb{E}[u_i(commit, A^*_{-i}) | B, I_i] = \min_{B\in\mathcal{B}} \left\{ \underbrace{\mathbb{P}(\mathcal{R}|B, I_i) u_i(commit, A_{-i}^*| B ; \mathcal{R})    }_{\text{When the leader is rational}} + \underbrace{\mathbb{P}(\overline{\mathcal{R}}|B, I_i) u_i(commit, A_{-i}^*| B ; \overline{\mathcal{R}})}_{\text{When the leader is Byzantine}} \right\}.
\end{equation}
Here, $\mathbb{P}(\mathcal{R}|B,I_i) $ (or $\mathbb{P}(\overline{\mathcal{R}}|B,I_i) $) denotes $i$'s inferred posterior probability of the leader being rational (or Byzantine) conditional on information $I_i$ and a given Byzantine strategy profile $B$, with
\begin{equation}
\mathbb{P}(\overline{\mathcal{R}}|B,I_i) = 1  - \mathbb{P}(\mathcal{R}|B,I_i),
\end{equation}
and $u_i(commit, A_{-i}^*| B ; \mathcal{R})$ denotes (with a slight abuse of notation) $i$'s payoff when she commits, other rational nodes follow $A_{-i}^*$, Byzantine nodes follow $B$, and the leader is rational; $u_i(commit, A_{-i}^*| B ; \overline{\mathcal{R}})$ is defined analogously.
\paragraph{Rational Nodes' Information Sets}

In this section, we introduce the notation for rational nodes' information sets. Our main analysis focuses on $p\in(0,1)$ and $q\in(0,1]$; we consider the remaining endpoints later.
Define $\mathcal{I}^R$
as the collection of commit-stage information sets that are consistent with a rational node being chosen as the leader, we then have

\begin{lemma} \label{lemma_inference_about_leader}
	In an equilibrium with $p\in(0,1)$ and $q\in(0,1]$, if the leader is rational, then
	\begin{equation}\label{eq:IR}
	\mathcal{I}^R\equiv
	\left\{(z,k): z\in\{0,1\} \ \text{ and }\ k\in \mathcal{S}(p,q)\right\},
	\end{equation}
	where $\mathcal{S} (p,q)$ is a set indexed by $p$ and $q$ defined as
	\begin{equation}\label{eq:E}
	\mathcal{S} (p,q) \equiv \left[(n-f) p q, (n-f) p q + f p \right].
	\end{equation}
\end{lemma}

Lemma~\ref{lemma_inference_about_leader} says that whenever the leader is rational, every rational node ends up receiving a total number of messages that falls inside one predictable range, whether or not she happens to hear from the leader directly. A node can therefore compare what she actually received against this benchmark range: any count outside it could only have been produced by a Byzantine leader.

To see Lemma \ref{lemma_inference_about_leader}, note that given the communication parameters $p$ and $q$, when the leader is rational, $(n-f)p$ rational backups receive $\texttt{message}$, and each of these backups forward it to others with probability $q$; $f p$ Byzantine backups receive $\texttt{message}$, who arbitrary choose whether to forward or not. Therefore, a rational node receives $(n-f)p q$ $\texttt{messages}$ from rational peers and any number within 0 to $f p$ from Byzantine peers, and thus all rational nodes will receive $k\in \mathcal{S}(p,q)$ $\texttt{messages}$.

For ease of exposition, we also partition $\mathcal{I}^R$ by whether $z=0$ or $z=1$, so that
\begin{align}
\mathcal{I}^0\equiv & \big\{\{z,k\}:\, \{z,k\}\in \mathcal{I}^R\, \text{ and }\, z=0 \big\} \ \text{ and } \quad \mathcal{I}^1\equiv  \big\{\{z,k\}:\, \{z,k\}\in \mathcal{I}^R\, \text{ and }\, z=1 \big\} . \label{eq:partition}
\end{align}So, $\mathcal{I}^0\cup\mathcal{I}^1=\mathcal{I}^R$ and $\mathcal{I}^0\cap\mathcal{I}^1=\emptyset$.

A rational backup node~$i$ with information $I_i\notin\mathcal{I}^R$ at the commit-stage can infer that the leader is definitely Byzantine, i.e., $\mathbb{P}(\overline{\mathcal{R}}|B,I_i\notin\mathcal{I}^R)=1$. Commit-stage information $I_i\in\mathcal{I}^R$, however, does not guarantee a rational leader, as a Byzantine leader may also induce node $i$ to reach information $I_i\in\mathcal{I}^R$.

\subsection{Rational Nodes' Inference about Other Rational Nodes' Information Sets}

We now take note of another important observation about how a rational node would infer about other rational nodes' information sets.

\begin{figure}[tbp]
    \centering
    \caption{Illustration of the key takeaway of Lemma \ref{lemma_inference_about_others}: When the leader is Byzantine, the pair of the actual number of $\texttt{messages}$ a node receives and her inference about the number of  $\texttt{messages}$ any other node receives must be within the green region in the figure.} \label{figure_lemma2}
        \includegraphics[width=.6\textwidth]{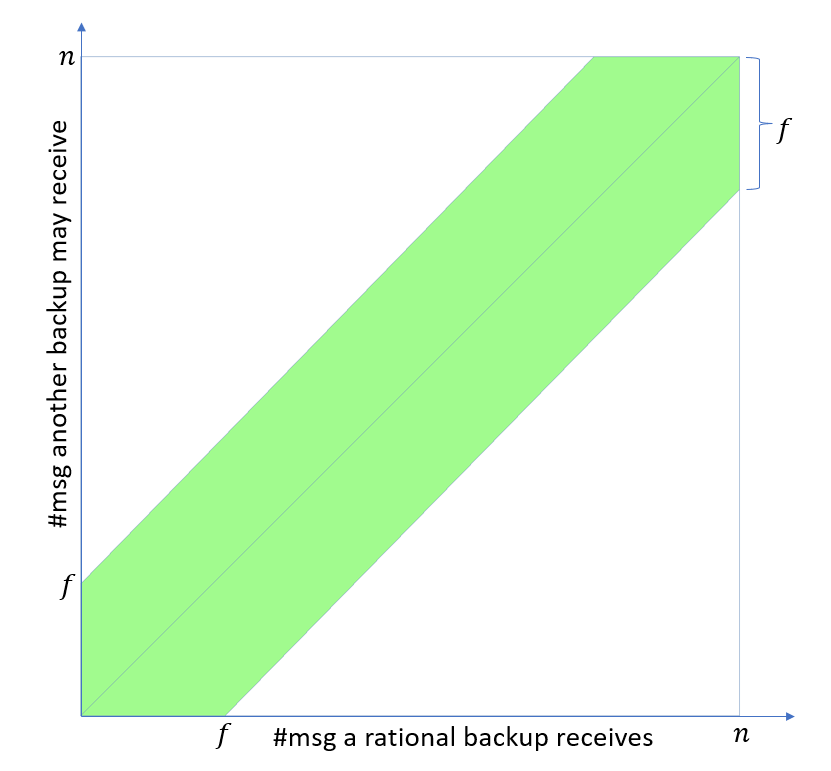}
\end{figure}

\begin{lemma} \label{lemma_inference_about_others}
For any $k\in[0,(n-f)q+f]$ and $z\in\{0,1\}$, there is a set of Byzantine strategy profiles $\mathcal{B}^z(k)$ such that, when the leader is Byzantine, a rational node $i$ receives local information $(z,k)$ while other rational nodes receive any measure of forwarded $\texttt{messages}$ in $ [\max\{0, k-f\}, k) $.
\end{lemma}

Lemma~\ref{lemma_inference_about_others} formalizes the following inference problem: a node cannot conclude from her own message count that everyone else saw as much evidence as she did. This is because a Byzantine leader, by coordinating with Byzantine backups, can selectively deliver messages. Therefore, a node must always account for the possibility that other nodes received noticeably more or fewer messages than she did --- up to a difference equal to the entire Byzantine population.

Specifically, a node who sees $k$ forwarded messages cannot infer that everyone else saw at least $k$ forwarded messages. This is because a Byzantine leader, coordinating with Byzantine backups, can forward messages unevenly, so in the worst case other rational nodes may have seen up to $f$ fewer forwarded messages. This is the source of the contagion in beliefs that drives our subsequent results.
Figure \ref{figure_lemma2} illustrates a key takeaway of Lemma \ref{lemma_inference_about_others}, that is, when the leader is Byzantine, a backup who receives $k$ $\texttt{messages}$ infers that the number of $\texttt{messages}$ any other node receives must be within $[k-f, k+f]$, subject to a lower bound of 0 and upper bound of $n$ (that is, $ [\max\{0, k-f\}, \min\{n, k+f\}] $). In other words, with a Byzantine leader, the pair of the number of $\texttt{messages}$ a node receives and her inference about the number of  $\texttt{messages}$ any other node receives must be within the green region in Figure \ref{figure_lemma2}.
Because in subsequent analysis we will be only interested in the case in which other nodes receive fewer \texttt{messages}, the statement in Lemma~\ref{lemma_inference_about_others} focuses only on $ [\max\{0, k-f\}, f) $ instead of $ [\max\{0, k-f\}, \min\{n, k+f\}] $.

\begin{figure}[tbp]
	\centering
	\caption{Illustration of $\mathcal{B}^1(k)$ and $\mathcal{B}^0(k)$: The leader is Byzantine, and he sends $\texttt{message}$ to $\max\left\{0, \frac{k-f}{q} \right\}$ rational backups \textit{including} (\textit{excluding}) $i$ and all Byzantine backups; $\min\{f,k\}$ Byzantine backups forward $\texttt{message}$ to $i$; all Byzantine backups forward $\texttt{message}$ to all other rational backups with probability $l/f$ where $l\in\left[0,\min\{f,k\}\right)$. The set of strategies $\mathcal{B}^1(k)$ ($\mathcal{B}^0(k)$) have the following outcome: Node $i$ receives $k$ $\texttt{messages}$, with (without) one from the leader, while other rational nodes receive an arbitrary measure of $ l + \max\{0,k-f\} \in [\max\{0, k-f\}, k) $ $\texttt{messages}$.	\label{fig:A01}}
	\begin{tabular}{cc}
		\includegraphics[width=.5\textwidth]{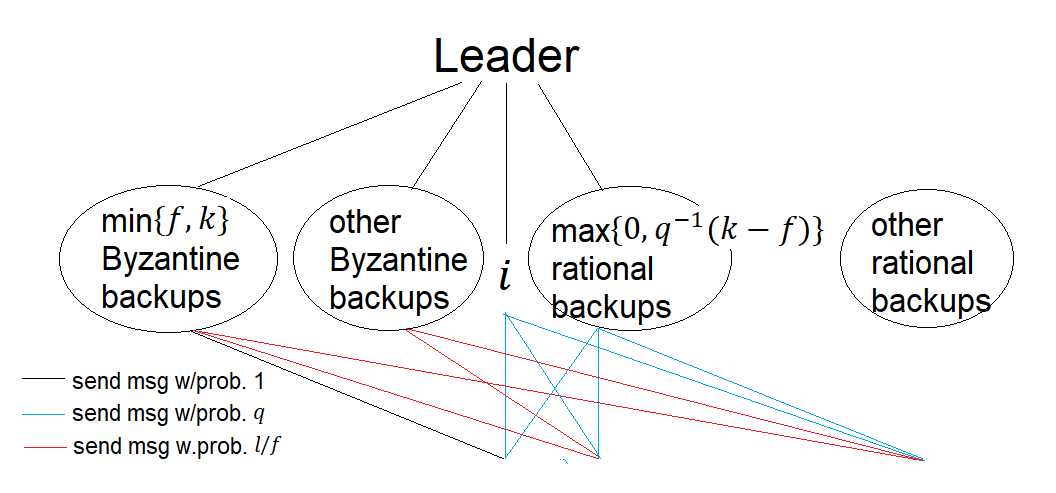} &
		\includegraphics[width=.5\textwidth]{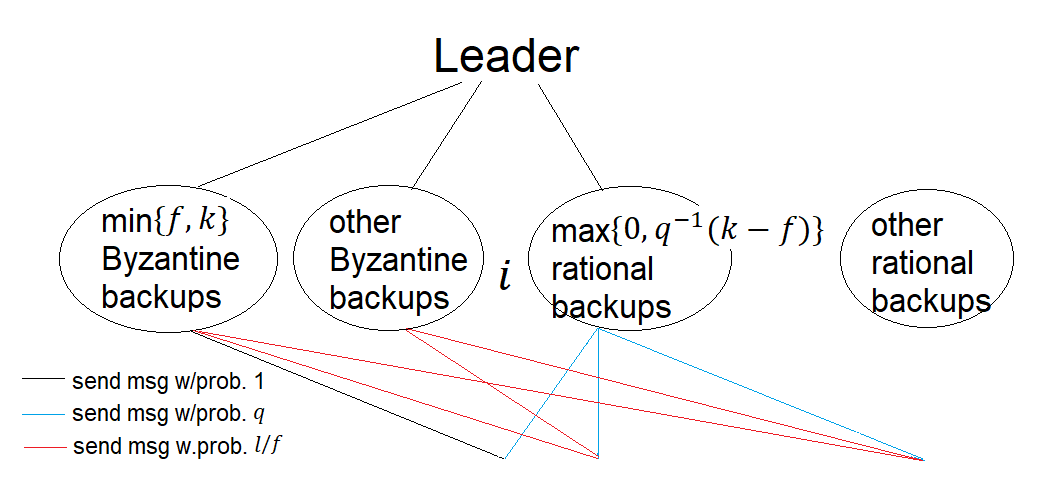} \\
		$\mathcal{B}^1(k)$ &
		$\mathcal{B}^0(k)$
	\end{tabular}
\end{figure}

To prove Lemma \ref{lemma_inference_about_others}, we can construct $\mathcal{B}^z(k)$ as follows: A strategy profile $B \in \mathcal{B}^z(k)$ specifies that when the leader is Byzantine, he sends $\texttt{message}$ to $\max\left\{0, \frac{k-f}{q} \right\}$ rational backups (excluding $i$ if $z=0$ or including $i$ if $z=1$) and all Byzantine backups; $\min\{f,k\}$ Byzantine backups forward $\texttt{message}$ to $i$; and all Byzantine backups forward $\texttt{message}$ to all other rational backups with probability $l/f$, where $l\in\left[0,\min\{f,k\}\right)$. Such a strategy $B$ leads to $i$ receiving $k$ $\texttt{messages}$ while other rational nodes receiving $ l + \max\{0,k-f\} \in [\max\{0, k-f\}, k) $ $\texttt{messages}$ under a Byzantine leader. The set $\mathcal{B}^z(k)$ will play a special role in later proofs. Figure \ref{fig:A01} illustrates the strategy profiles.

\subsection{Relation between $\mathcal{E}$, $\mathcal{I}^R$, and $\mathcal{S}(p,q)$}\label{sub:relation}

In this section, we characterize the relation between the commit sets $\mathcal{E}$, set $\mathcal{I}^R$, and $\mathcal{S}(p,q)$.
Lemma~\ref{lemma:B.not.commit} starts with an iterated elimination of strictly dominated strategies argument and shows that all rational nodes who know the leader is Byzantine (except for a zero measure of them) have an incremental payoff from committing relative to not committing of $-c$, and thus do not commit.

\begin{lemma}\label{lemma:B.not.commit}
	When $p\in(0,1)$ and $q\in(0,1]$, a rational backup who knows the leader is Byzantine has a multiprior expected utility from committing to \textup{\texttt{message}} equal to $\min_{B\in\mathcal{B}} u_i(commit, A_{-i}^*| B, \overline{\mathcal{R}})=-c$ and thus does not commit \textup{\texttt{message}}.
\end{lemma}

Lemma~\ref{lemma:B.not.commit} formalizes the role of worst-case reasoning once a
backup's local information reveals that the leader is Byzantine. A rational node who becomes certain that the leader is Byzantine will never commit. The logic is a domino effect: a node with very few messages fears that others received none at all and thus cannot commit; knowing this, a node with somewhat more messages fears that others are in the first group and will not commit; and so on. Since committing while others do not means paying the penalty, worst-case reasoning leads every node who knows the leader is Byzantine to stay out.

\begin{figure}[tbp]
    \centering
    \caption{Illustration of the intuition behind the first two induction steps in the proof of Lemma~\ref{lemma:B.not.commit} \label{figure_lemma3}}
        \includegraphics[width=.6\textwidth]{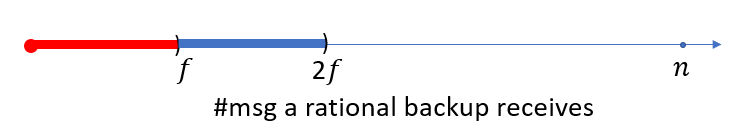}
\end{figure}

A formal proof of Lemma~\ref{lemma:B.not.commit} with all details covered is given in Appendix~\ref{sec:proof.lem3}. The proof is based on an induction argument, for which Figure~\ref{figure_lemma3} illustrates its first two steps. A rough intuition goes as follows:
First, when a backup receives any number within $[0,f)$ of $\texttt{messages}$ (the red region), if she believes that the leader is Byzantine, then by Lemma \ref{lemma_inference_about_others} she will find it possible that other rational backups receive no $\texttt{messages}$.  Since these agents without any $\texttt{message}$ cannot commit, they do not commit in these scenarios. Knowing this possibility, any rational and ambiguity averse backup receiving $[0,f)$ $\texttt{messages}$ will find it optimal to not commit.
Second, when a backup receives any number within $[f,2f)$ of $\texttt{messages}$ (the blue region), if she believes that the leader is Byzantine, then by Lemma \ref{lemma_inference_about_others} she will find it possible that other rational backups receive $[0,f)$ $\texttt{messages}$ and thus do not commit (per the previous step). Therefore, in this case, any rational and ambiguity-averse backup receiving $[f,2f)$ $\texttt{messages}$ will also find it optimal to not commit. The domino effect also extends to message counts above
$\mathcal{S}(p,q)$. Since the width of $\mathcal{S}(p,q)$
is $fp<f$ for $p<1$, a backup receiving a measure of
\texttt{messages} just above $\mathcal{S}(p,q)$ deems it
possible, by Lemma~\ref{lemma_inference_about_others},
that other backups receive a measure below
$\mathcal{S}(p,q)$ and therefore do not commit.
The induction can then proceed to progressively higher
message counts without relying on non-commitment at any
information set inside $\mathcal{S}(p,q)$.

At the commit stage, a node's information includes how many \texttt{messages} she has received and whether she receives \texttt{message} from the leader. If this information is inconsistent with a rational leader's strategy given $p$ and $q$, the node infers that the leader is Byzantine. By Lemma~\ref{lemma:B.not.commit}, the node would not commit in this case. Specifically, it implies that if the number of $\texttt{messages}$ a rational backup receives lies in $[0,n] \backslash \mathcal{S} (p,q)$ (recall the Definition in \eqref{eq:E}), she can immediately infer that the leader is Byzantine (by Lemma \ref{lemma_inference_about_leader}) and therefore decide not to commit.

Therefore, a rational node commits to \texttt{message} only if her information set is consistent with the leader being rational.
Proposition~\ref{coro:E=S} characterizes commit decisions if an equilibrium with a consensus outcome exists, and further shows that the reverse is also true. Formal proof of the proposition is in Appendix~\ref{sec:proof.prop1}.

\begin{proposition}\label{coro:E=S}

	In a symmetric equilibrium with a consensus outcome with $p\in(0,1)$ and $q\in(0,1]$, we have
    $$ \mathcal{E}^0=\mathcal{E}^1 =\mathcal{S}(p,q).$$
\end{proposition}

Proposition \ref{coro:E=S} pins down the equilibrium commit rule in any equilibrium with a consensus outcome. A rational node commits exactly when her local information is consistent with a rational leader. If her information is inconsistent with a rational leader, she knows the leader is Byzantine and, under worst-case reasoning, does not commit (Lemma \ref{lemma:B.not.commit}). Conversely, if her information is consistent with a rational leader and an equilibrium with a consensus outcome is being played, she must be willing to commit --- for otherwise a positive measure of rational nodes would fail to commit even under a rational leader, and consensus could never succeed.

It is worth noting that although we have formulated the rational nodes' utility under ambiguity aversion based on the multiprior approach \citep{gilboa1993updating}, the key argument that leads to our Proposition \ref{coro:E=S} only relies on the ``worst-case scenario,'' rather than the expectation over potentially possible priors (which nests the consideration of the worst-case scenario only). In other words, we have shown that a rational node whose information set is \textit{inconsistent} with a rational leader’s strategy will see the possibility of ``the leader being Byzantine'' in (\ref{formulation}), and hence does not commit to avoid the penalty of $-c$. This worst-case scenario argument is implicit in the computer science literature on BFT protocols.

\section{Equilibrium Characterization}
\label{section:eqm2}

Section \ref{section:eqm1} has laid out the necessary structures of a symmetric equilibrium with a consensus outcome. We now further characterize conditions under which symmetric equilibria with consensus outcomes indeed exist.

\subsection{Bayesian Updating and Multiprior Expected Utilities}

In Section \ref{sub:relation}, we have pointed out that in a symmetric equilibrium with a consensus outcome with $p\in(0,1)$ and $q\in(0,1]$, a rational node $i$ with information set $I_i\not\in\mathcal{I}^R$ infers that the leader is definitely Byzantine and thus always envisions a worst-case payoff $-c$ from committing to $\texttt{message}$. However, a rational node~$i$ with an information set $I_i\in\mathcal{I}^R$ may still see the leader as rational or Byzantine with positive probabilities.

The above logic implies that given the conjectured symmetric equilibrium with a consensus outcome under $p\in(0,1)$ and $q\in(0,1]$, a rational node $i$ has only two payoff-relevant potential information partition for her commitment decision: either $I_i\in\mathcal{I}^R$, or $I_i\not\in\mathcal{I}^R$; and, conditional on $\mathcal{I}^R$, she needs to calculate the probability of the leader being rational within a multiprior framework in (\ref{formulation}) laid out in Section \ref{sub:utility} as a part of her expected utility from committing.\footnote{Belief-updating in a multi-prior framework has a long-standing literature, because of some of its undesired features like ``dilation,'' causing the unappealing feature that ``all news are bad news;'' see, e.g., \citealp{seidenfeld1993dilation}. By focusing on the information sets with coarsest partitions, our analysis circumvents this issue in the canonical multi-prior setting \citep{gilboa1993updating} so that we can invoke the standard Bayesian updating. For some related studies in this topic, see \cite{gul2021evaluating}.}  This probability and utility are characterized in the following lemmas. The lemmas are using $\mathcal{I}^{z}$, defined in~ \eqref{eq:partition} as the collection of commit-stage information sets
that are consistent with the leader being rational and $z\in\left\{0,1\right\}$, i.e., receiving \texttt{message} from the leader or not. \begin{lemma} \label{worst_P}
	In a symmetric equilibrium with $p\in(0,1)$ and $q\in(0,1]$, a rational node~$i$ with an information set in $\mathcal{I}^z$ has a posterior probability of the leader being rational given by
	\begin{equation}
	\min_{B\in\mathcal{B}}\mathbb{P}(\mathcal{R}|B, \mathcal{I}^z) = \mathbb{P}(\mathcal{R}|B \in \mathcal{B}^z(k), \mathcal{I}^z) =
	\left\{
	\begin{array}{cc}
	\frac{p(n-f)}{p(n-f)+f}, \text{ if } z=1;  \\
	\frac{(1-p)(n-f)}{(1-p)(n-f)+f}, \text{ if } z=0.
	\end{array}
	\right.
	\end{equation}
\end{lemma}

\begin{proof}
	Consider a symmetric perfect Bayesian equilibrium  with $p\in(0,1)$ and $q\in(0,1]$. When $z=1$, notice that for any $B\in \mathcal{B}$
	\begin{eqnarray}
	\mathbb{P}(\mathcal{R}|B,\mathcal{I}^1)
	& = &
	\frac{\mathbb{P}(\mathcal{I}^1|B,\mathcal{R}) \mathbb{P}(\mathcal{R})}{\mathbb{P}(\mathcal{I}^1|B,\mathcal{R}) \mathbb{P}(\mathcal{R}) + \mathbb{P}(\mathcal{I}^1|B,\overline{\mathcal{R}}) \mathbb{P}(\overline{\mathcal{R}})} \nonumber \\
	&=&
	\frac{ p \mathbb{P}(\mathcal{R})}{ p \mathbb{P}(\mathcal{R}) + \mathbb{P}(\mathcal{I}^1|B,\overline{\mathcal{R}}) \mathbb{P}(\overline{\mathcal{R}})} \nonumber \\ &=&
	\frac{p (n-f)}{p(n-f) + \mathbb{P}(\mathcal{I}^1|B,\overline{\mathcal{R}}) f}
	\geq
	\frac{p (n-f)}{p(n-f)+f}, \label{Bayesian_update1}
	\end{eqnarray}
	where the last equality holds when
	$B\in\mathcal{B}^1(k)$. In contrast, when $z=0$, we have for any $B\in\mathcal{B}$
	\begin{eqnarray}
	\mathbb{P}(\mathcal{R}|B,\mathcal{I}^0)
	& = &
	\frac{\mathbb{P}(\mathcal{I}^0|B,\mathcal{R}) \mathbb{P}(\mathcal{R})}{\mathbb{P}(\mathcal{I}^0|B,\mathcal{R}) \mathbb{P}(\mathcal{R}) + \mathbb{P}(\mathcal{I}^0|B,\overline{\mathcal{R}}) \mathbb{P}(\overline{\mathcal{R}})} \nonumber \\
	& = &
	\frac{ (1-p)\mathbb{P}(\mathcal{R})}{ (1-p)\mathbb{P}(\mathcal{R}) + \mathbb{P}(\mathcal{I}^0|B,\overline{\mathcal{R}}) \mathbb{P}(\overline{\mathcal{R}})} \nonumber
	\\ & = &
	\frac{(1-p)(n-f)}{(1-p)(n-f) + \mathbb{P}(\mathcal{I}^0|B,\overline{\mathcal{R}}) f}
	\geq
	\frac{(1-p)(n-f)}{(1-p)(n-f)+f}, \label{Bayesian_update0}
	\end{eqnarray}
	where the last equality holds when
	$B\in\mathcal{B}^0(k)$.
\end{proof}

Lemma \ref{worst_P} gives the worst-case posterior probability that the leader is rational; it is ``worst-case'' because a Byzantine leader can perfectly mimic the local evidence that a rational leader would generate. Receiving the leader's $\texttt{message}$ directly is good news about the leader when $p$ is high and bad news when $p$ is low, while missing the leader's $\texttt{message}$ has the opposite interpretation. Notably, the forwarding parameter $q$ affects which message counts are consistent with a rational leader, but it does not enter the posterior odds.

\begin{lemma}\label{keylemma}
	In a symmetric equilibrium with a consensus outcome with $p\in(0,1)$ and $q\in(0,1]$, a rational node~$i$ with an information set in $\mathcal{I}^R$ gets the following utility from committing to \textup{$\texttt{message}$}:
	$$\min_{B\in\mathcal{B}} \mathbb{E}[u_i(commit, A^*_{-i}) | B, \mathcal{I}^z]  = \min_{B\in\mathcal{B}}\{\mathbb{P}(\mathcal{R}|B, \mathcal{I}^z)\} R +
	\left(1 -
	\min_{B\in\mathcal{B}}\{\mathbb{P}(\mathcal{R}|B, \mathcal{I}^z)\} \right)
	\left(-c \right) .$$
\end{lemma}
\begin{proof}
	First, notice that if $\mathcal{E}\neq \emptyset$, then $\forall B \in \mathcal{B}, u_i(commit, A_{-i}^*| B, \mathcal{R}) = R$. This is because when the leader is rational, a rational node~$i$ knows that in an equilibrium with $p\in(0,1)$ and $q\in(0,1]$, all rational nodes receive $\{z,k\}\in \mathcal{I}^R$ \texttt{messages} regardless of Byzantine backups' strategies. By
	Proposition~\ref{coro:E=S} if an equilibrium with a consensus outcome exists, all rational nodes who receive $\{z,k\}\in \mathcal{I}^R$ commit to \texttt{message}. Thus, for $i$, committing to \texttt{message} yields $R$.
	Then,
	\begin{eqnarray*}
		\mathbb{E}[u_i(commit, A^*_{-i})| B, \mathcal{I}^z]  & = & \mathbb{P}(\mathcal{R}|B, \mathcal{I}^z) R +  (1 - \mathbb{P}(\mathcal{R}|B, \mathcal{I}^z) ) u_i(commit, A_{-i}^*| B , \overline{\mathcal{R}}) \nonumber \\
		&=&
		\mathbb{P}(\mathcal{R}|B, \mathcal{I}^z) \left( R - u_i(commit, A_{-i}^*| B , \overline{\mathcal{R}}) \right) + u_i(commit, A_{-i}^*| B , \overline{\mathcal{R}}) \nonumber \\
		&\geq&
		\min_{B\in\mathcal{B}}\{\mathbb{P}(\mathcal{R}|B, \mathcal{I}^z)\} \left( R - u_i(commit, A_{-i}^*| B , \overline{\mathcal{R}}) \right) + u_i(commit, A_{-i}^*| B , \overline{\mathcal{R}}) \nonumber
		\\
		&=&
		\min_{B\in\mathcal{B}}\{\mathbb{P}(\mathcal{R}|B, \mathcal{I}^z)\} R +
		\left(1 -
		\min_{B\in\mathcal{B}}\{\mathbb{P}(\mathcal{R}|B, \mathcal{I}^z)\} \right)
		u_i(commit, A_{-i}^*| B, \overline{\mathcal{R}}) \nonumber \\
		&\geq&
		\min_{B\in\mathcal{B}}\{\mathbb{P}(\mathcal{R}|B, \mathcal{I}^z)\} R +
		\left(1 -
		\min_{B\in\mathcal{B}}\{\mathbb{P}(\mathcal{R}|B, \mathcal{I}^z)\} \right)
		\underbrace{\min_{B\in\mathcal{B}}\left\{u_i(commit, A_{-i}^*| B , \overline{\mathcal{R}}) \right\}}_{(*)}
	\end{eqnarray*}
	By Lemma~\ref{worst_P}, both inequalities obtain equality in the above statement when $B\in\mathcal{B}^z(k)$.
	Furthermore, by Lemma~\ref{lemma:B.not.commit}, the term $(*)$ equals $-c$.
\end{proof}

Lemma \ref{keylemma} shows that at any information set consistent with a rational leader, committing is a gamble: if the leader is indeed rational, all rational nodes commit, consensus succeeds, and she earns the reward; if the leader turns out to be Byzantine, then in the worst case consensus fails and she pays the penalty. The value of this gamble is computed at the worst-case posterior of Lemma~\ref{worst_P}.

With the probabilities characterized in Lemma~\ref{worst_P} and utilities from committing \texttt{message} stated in Lemma~\ref{keylemma}, we can pin down conditions under which an equilibrium with a consensus outcome exists.

\subsection{Existence of Equilibrium with a Consensus Outcome}

An equilibrium with a consensus outcome exists if and only if the utility from committing is larger than utility from not committing when other nodes are playing committing strategies.

\begin{proposition}\label{prop:other.p}
	There exists a symmetric equilibrium with a consensus outcome with $p\in(0,1)$  and $q\in(0,1]$ if and only if
	\begin{equation}\label{eq:cond.other.p}
	\left\{
	\begin{array}{l}
	\frac{f}{p(n-f)+f} (-c) + \frac{p (n-f)}{p(n-f)+f} R \geq 0 , \\
	\frac{f}{(1-p)(n-f)+f} (-c) + \frac{(1-p) (n-f)}{(1-p)(n-f)+f} R \geq 0.
	\end{array}
	\right.
	\end{equation}
\end{proposition}
\begin{proof}
	To prove equilibrium existence, we  show that under condition~\eqref{eq:cond.other.p},  for a rational node~$i$, if all other nodes $j\neq i$ commit to $\texttt{message}$ if and only if they have information set in $\mathcal{I}^0$ or $\mathcal{I}^1$, then $i$ also finds it optimal to commit to $\texttt{message}$ if and only if she has information set in $\mathcal{I}^0$ or $\mathcal{I}^1$.

	Suppose that all other rational nodes $j\neq i$ commit to $\texttt{message}$ when they have an information set in $\mathcal{I}^0$ or $\mathcal{I}^1$.
	Then for a rational node~$i$ with commit-stage information set $\mathcal{I}^0$, by Lemma~\ref{worst_P} and~\ref{keylemma}, the utility from committing to $\texttt{message}$ is
	\begin{equation}\label{eq:commit.0}
\min_{B\in\mathcal{B}} \mathbb{E}[u_i(commit, A^*_{-i})| B, \mathcal{I}^0]  =  \frac{(1-p)(n-f)}{(1-p)(n-f)+f}\, R - \frac{f}{(1-p)(n-f)+f}\,c \, .
	\end{equation}
	Similarly, for a rational node~$i$ with commit-stage information set $\mathcal{I}^1$,
	\begin{equation}\label{eq:commit.1}
	\min_{B\in\mathcal{B}} \mathbb{E}[u_i(commit, A^*_{-i})| B, \mathcal{I}^1]  =\frac{p(n-f)}{p(n-f)+f}\, R - \frac{f}{p(n-f)+f}\,c\, .
	\end{equation}
	Both \eqref{eq:commit.0} and~\eqref{eq:commit.1} are positive if and only if condition~\eqref{eq:cond.other.p} holds.\end{proof}

Proposition~\ref{prop:other.p} says that when the leader's message reaches only some of the nodes, an equilibrium in which consensus can succeed exists exactly when the reward from successful agreement is large enough relative to the penalty for committing to a failed message. The reason there are two requirements is that, under a rational leader, some nodes hear from the leader directly while others do not, and both groups must find committing worthwhile; the group with the weaker evidence is the one that determines whether consensus can be sustained.

When $p\in(0,1)$, both receiving and not receiving the leader's $\texttt{message}$ are consistent with the leader being rational, so rational nodes must be willing to commit in both situations. Condition \eqref{eq:cond.other.p} is exactly this pair of participation constraints, evaluated at the worst-case posteriors of Lemma \ref{worst_P}. It can be written compactly as $\min\{p,1-p\}\,(n-f)R\geq f c$. Receiving the leader's $\texttt{message}$ directly is relatively strong evidence of a rational leader when $p$ is high, and relatively strong evidence of a Byzantine leader when $p$ is low; the binding constraint always comes from the weaker piece of evidence, and the two conditions are jointly easiest to satisfy at $p=1/2$.

\subsection{A Complete Equilibrium Characterization for Given $(p,q)$}

Looking back at Definition~\ref{def:eqm}, we have characterized the commit strategies $\tilde{C}$ by characterizing $\mathcal{E}^0$ and $\mathcal{E}^1$ for the given communication parameters $p$ and $q$.\footnote{While in our analysis in the previous sections we have focused on backups' commit decisions, the rational leader also commits when $k\in \mathcal{S}(p,q)$. Note that being a rational leader is covered by the case of $z=1$, as we can view the leader gets his own \texttt{message} automatically.}

 Combining Proposition \ref{coro:E=S} (which pins down the commit sets in any equilibrium with a consensus outcome), Proposition \ref{prop:other.p} (which gives the existence condition), and the observation that gridlock is always an equilibrium, we obtain the following theorem to summarize our results.
\begin{theorem}\label{maintheorem}
    Fix exogenous communication parameters $p\in(0,1)$ and $q\in(0,1]$. All symmetric equilibria are completely characterized as follows:
	\begin{enumerate}
		\item
		A \textbf{gridlock equilibrium} always exists, in which nodes never commit regardless of the communication outcome. That is, $\mathcal{E}=\emptyset$.
		\item  For $p\in(0,1)$: an equilibrium with a consensus outcome (an \textbf{interval-$\mathcal{E}^0$-equilibrium}) exists if and only if		\begin{equation}\label{eq:fixedpq.interior}
		\min\{p,\,1-p\}\, (n-f)\, R \geq f c.
		\end{equation}
            In this equilibrium, a backup commits if and only if receiving
		$k \in \mathcal{S}(p,q)\equiv\left[(n-f)pq,(n-f)pq+fp\right]$ \texttt{messages}, regardless of whether receiving any from the leader.
		That is, $\mathcal{E}^0 = \mathcal{E}^1 = \mathcal{S}(p,q)$.
\end{enumerate}
\end{theorem}

\noindent Theorem~\ref{maintheorem} says that for any given communication environment there are exactly two kinds of equilibria. First, a gridlock equilibrium always exists: if every node expects everyone else to never commit, then no one commits, and no reward scheme can rule this out. Second, an equilibrium in which consensus succeeds under a rational leader exists only when the reward from successful agreement is large enough, relative to the penalty for a wrong commit, to compensate nodes for the worst-case possibility that the leader is Byzantine. Consensus is therefore never guaranteed by protocol rules alone --- it hinges on incentives. This is the economic content beyond the computer-science view, which simply prescribes honest behavior: consensus succeeds only under \textit{incentive compatibility under adversarial uncertainty}, meaning that rewards must be set high enough that even a worst-case Byzantine deployment leaves rational nodes willing to commit.

The intuition for the first point in Theorem \ref{maintheorem} closely follows that for Lemma \ref{lemma:B.not.commit}. To repeat, the first step of the reasoning is that if a rational node receives a measure of messages in $[0, f)$, then (by Lemma 2), he knows it is possible that other backups received no messages, and therefore did not commit. So, he does not commit. The second step of the reasoning is that if he receives a measure of messages in $[f, 2f)$, then (by Lemma 2) he knows it is possible that other backups received a measure of messages in $[0, f)$. He knows that in that case they do not commit, so he does not commit. Iterating, we have an equilibrium in which no one commits. The max-min (worse case) objective of the agents plays a role in this argument, but mostly in obtaining Lemma \ref{lemma_inference_about_others}. Once we get Lemma \ref{lemma_inference_about_others}, the logic in the first point in Theorem \ref{maintheorem} is really a direct result of the higher-order reasoning implied by rationality, and has a somewhat familiar flavor of iterated deletion of strictly dominated strategies.
Note that as $c\rightarrow +\infty$, only the gridlock equilibrium survives.

\paragraph{The endpoint $p=1$.}
The endpoint $p=1$, in which a rational leader's \texttt{message} reaches every backup --- the case closest to the tradition in the CS literature --- is qualitatively different and is not the limit of the interior case. For every $p<1$, both $z=1$ and $z=0$ occur for a positive measure of rational backups when the leader is rational, so both information classes must satisfy incentive constraints. At $p=1$, however, every rational backup receives the leader's \texttt{message} when the leader is rational, and the $z=0$ constraint drops out. Thus the constraint for the existence of equilibrium with consensus outcome is weaker than in Theorem~\ref{maintheorem}. The complete equilibrium characterization for $p=1$ and a fixed $q$ is therefore as follows.

\begin{corollary}[Singleton-$\mathcal{E}^0$-equilibrium at $p=1$]\label{cor:pone}
Fix $p=1$ and $q\in(0,1]$. A gridlock equilibrium always exists. An equilibrium with a consensus outcome (a \textbf{singleton-$\mathcal{E}^0$-equilibrium}) exists if and only if
\begin{equation}\label{eq:fixedpq.one}
    (n-f)R\geq fc.
\end{equation}
In such an equilibrium, rational backups commit after $z=1$ exactly when $k\in\mathcal S(1,q)$, and after $z=0$ only in the edge case $k=(n-f)q+f$; that is, $\mathcal E^1=\mathcal S(1,q)$ and $\mathcal E^0=\{(n-f)q+f\}$.
\end{corollary}

\noindent Corollary~\ref{cor:pone} formalizes the preceding discussion. In the special case where a rational leader's message reaches every single node, consensus is easier to sustain: the reward requirement is weaker than in the general case, because only nodes who heard from the leader need to be convinced to commit. In this equilibrium, a node commits when she heard from the leader and her total evidence is consistent with a rational leader. There is one boundary exception: a node who did not hear from the leader commits only when she receives the largest number of messages that is physically possible, which proves to her that everyone else heard the leader and will commit.

This boundary exception is the singleton in \(\mathcal E^0\). A backup who does not receive the leader's \texttt{message} at $p=1$ knows the leader is Byzantine. Nevertheless, if she receives the maximum possible measure of forwarded messages, \(k=(n-f)q+f\), she can infer that all other rational backups received the leader's \texttt{message} and will commit. Because the endpoint equilibrium has a singleton \(\mathcal E^0\), we call it a \textbf{singleton-$\mathcal{E}^0$-equilibrium}. Appendix~\ref{section:pone} gives the proof of the corollary and detailed discussion.

One implication from Theorem~\ref{maintheorem} is that consensus success is an equilibrium outcome only if $R$ is large enough. Therefore, when $R$ is low, rational nodes may not commit even after observing local evidence consistent with a rational leader. In blockchain applications, $R$ can include block rewards and transaction fees associated with successful agreement on the current \texttt{message}. MEV\footnote{On MEV, see \cite{daian2020flash}, who introduce the concept in the context of decentralized exchanges, \cite{qin2022quantifying}, who quantify its magnitude across blockchains, and \cite{wu2025mev}, who study how MEV surplus is distributed across protocol participants.} requires more care: MEV that increases the value of agreement on the current \texttt{message} can be viewed as part of $R$, but MEV can also create a motive to make the current leader's \texttt{message} fail so that the opportunity to process transactions in \texttt{message} can be captured later. That second force is outside our model one-shot model as it relies on specifying continuation payoffs from the delay.

We close this section with two remarks. The first verifies the claim, made in Section \ref{sub:preferences}, that the common failure cost $\epsilon$ plays no role in the continuum analysis.

\begin{remark}[Why $\epsilon$ does not appear in Theorem \ref{maintheorem}]\label{remark:epsilon}
Theorem \ref{maintheorem} is written in terms of the incremental payoff from committing. Fix an information set at which the worst-case posterior that the leader is rational is $\pi$ (as given by Lemma \ref{worst_P}). If a node commits, her worst-case expected payoff is $\pi R+(1-\pi)(-c-\epsilon)$. If she does not commit while all other rational nodes follow the candidate equilibrium, her atomistic deviation does not change whether almost all rational nodes commit, so her worst-case expected payoff is $(1-\pi)(-\epsilon)$. Committing is therefore optimal if and only if
\[
 \pi R-(1-\pi)c\geq0,
\]
from which the common failure cost $\epsilon$ has cancelled. Thus, setting $\epsilon=0$ in the continuum analysis is without loss of generality: $\epsilon>0$ is not a separate model, but the same model with identical equilibrium conditions. This cancellation relies on nodes being atomistic; in the finite-node benchmark of Appendix~\ref{sec:finite}, where a single node's commit decision can itself cause consensus failure, $\epsilon$ strengthens the incentive to commit and enters the equilibrium condition explicitly.
\end{remark}

The second remark emphasizes a limitation of our one-view game that Theorem \ref{maintheorem} makes precise: there is \textit{no} equilibrium --- under any parameters --- in which consensus is achieved in every contingency, and the reason is informational rather than monetary.

\begin{remark}[No true one-view CS consensus guarantee]\label{remark:noCS}
In every equilibrium characterized in Theorem \ref{maintheorem}, a Byzantine leader can prevent a consensus outcome --- for example, by withholding valid $\texttt{messages}$ from a positive measure of rational nodes, or by generating local histories inconsistent with a rational leader. Importantly, within our one-view environment, payoff changes alone cannot overturn this conclusion: raising $R$, lowering $c$, or introducing the common failure cost $\epsilon$ can change nodes' willingness to commit at information sets where commitment is feasible, but cannot create missing $\texttt{messages}$, aggregate additional evidence, or replace a Byzantine leader. Nodes that receive no valid $\texttt{message}$ cannot commit to it, and nodes whose local information reveals a Byzantine leader do not commit under worst-case reasoning. The obstacle is thus informational, not monetary, and is in line with the known impossibility of one-round deterministic consensus. Achieving a true CS-style guarantee, in which safety, validity, and liveness hold across all admissible executions, would require changing the protocol and information structure --- for example, by adding further rounds and \textit{view changes} that replace a suspected Byzantine leader; see Section \ref{sub:multipleviews}.
\end{remark}

\subsection{Communication Choices}
\label{section:endogenous.main}

The baseline fixes \(p\) and \(q\) and studies the commit decision.  It removes one familiar explanation for consensus failure---private costs of sending and forwarding messages---so that the model can isolate a different friction. Even when communication is costless, local information is not common information. A node that observes evidence consistent with a rational leader cannot infer that other rational nodes observed equally strong evidence. Byzantine nodes can generate feasible histories in which some rational nodes receive fewer attestations and therefore do not commit.

Naturally, whether a nodes sends or forwards \(\texttt{message}\) can also be a strategic choice. We now ask what changes if \(p\) and \(q\) are added back to the strategy space. That is, a rational leader chooses the probability \(p\) with which her \(\texttt{message}\) reaches each backup, and a rational backup who receives the leader's \(\texttt{message}\) chooses the probability \(q\) with which she forwards it to each peer. The commit rule is chosen as before. The following theorem gives the equilibrium characterization for the extended game with positive $p$ and $q$. The proof and the formal definition of the extended equilibrium are in Appendix~\ref{section:endogenous}.

\begin{theorem}[Endogenous communication in the continuum]
\label{thm:endogenous}
All symmetric equilibria of the extended game with $p\in(0,1]$ and $q\in(0,1]$ are characterized as follows.
\begin{enumerate}
    \item A \textbf{gridlock equilibrium} always exists. In this equilibrium, rational nodes never commit after any communication outcome; that is, \(\mathcal E^0=\mathcal E^1=\emptyset\).

    \item \textbf{Interval-\(\mathcal E^0\)-equilibria} exist if and only if $ \frac{1}{2}(n-f)R\geq fc$.\\
    In these equilibria, a rational leader sends \(\texttt{message}\) to each backup with probability
    \[
        p\in
        \left[
        \frac{fc}{(n-f)R},
        1-\frac{fc}{(n-f)R}
        \right],
    \]
    a rational backup forwards \(\texttt{message}\), if received, with any probability \(q\in(0,1]\), and rational backups commit exactly when their message count is consistent with a rational leader:
    \[
        \mathcal E^0=\mathcal E^1=\mathcal S(p,q)
        =
        \left[(n-f)pq,\,(n-f)pq+fp\right].
    \]

    \item \textbf{Singleton-\(\mathcal E^0\)-equilibria} exist if and only if $ (n-f)R\geq fc$.\\
    In these equilibria, a rational leader sends \(\texttt{message}\) to each backup with probability \(p=1\), a rational backup forwards \(\texttt{message}\), if received, with any probability \(q\in(0,1]\), and rational backups commit according to
    \[
        \mathcal E^1=\mathcal S(1,q)
        =
        \left[(n-f)q,\,(n-f)q+f\right],
        \qquad
        \mathcal E^0=\{(n-f)q+f\}.
    \]
\end{enumerate}
\end{theorem}

Theorem~\ref{thm:endogenous} verifies that letting the leader choose how widely to send, and letting backups choose how intensively to forward, does not alter the central commitment mechanism. The same reward--penalty inequalities determine whether rational nodes are willing to commit at information sets consistent with a rational leader, while communication intensities feature indifference on the whole range. Thus, equilibria that are unique for a fixed communication environment correspond to
classes of equilibria in the endogenous-communication game. The reason is that each individual backup is of measure zero --- her own forwarding choice affects no one's information or payoff --- so communication intensities are only weakly pinned down. The gridlock equilibrium stays unchanged.

The theorem separates the commit decision from the communication decision. The commit-stage conditions are the same as in the fixed-\((p,q)\) analysis. Interior equilibria require the same reward-cost condition as Theorem~\ref{maintheorem}, and the endpoint \(p=1\) requires the same condition as Corollary~\ref{cor:pone}. Thus the baseline results are not an artifact of treating communication as exogenous: they capture the payoff-relevant commitment constraint in the one-view continuum model.

The costless-communication benchmark is useful because it shows that consensus failure need not be driven by costly message transmission. Even when forwarding is free, rational nodes may fail to commit because their local evidence does not guarantee that other rational nodes have enough evidence to commit. Appendix~\ref{section:endogenous} also discusses how forwarding costs and missed-forwarding penalties change the communication incentives.

\subsection{Implications for Designing Blockchain Systems} \label{section:discussion_implications}

In order to see how explicit incentive considerations affect the system design, notice that in a version of our game with honest nodes, the payoffs would be irrelevant.\footnote{Given that the model is simplified representation of blockchain protocols, the following implications should be read as comparative statics for communication environments and incentive parameters, not as a complete protocol-design prescription.} Moreover, with honest nodes setting any $p\in(0,1), q> 0$ and $\mathcal{E}^1=\mathcal{E}^0=\mathcal{S}(p,q)$ or $p=1, q\geq 0$, $\mathcal{E}^1=\mathcal{S}(1,q)$ and $\mathcal{E}^0=\{(n-f)q+f\}$ results in the same outcome -- reaching consensus on $\texttt{message}$ anytime the leader is rational, and failing consensus anytime a Byzantine leader deviates from prescribed strategy.\footnote{This statement uses the continuum benchmark: randomized communication intensities produce deterministic aggregate message counts. In a finite system, randomized delivery may leave some honest nodes without enough messages to commit unless additional rounds or deterministic full delivery are imposed.}

Any equilibrium with a consensus outcome in a blockchain system similarly
 reaches consensus on $\texttt{message}$ when the leader is rational and fails when a Byzantine leader deviates from a rational leader's strategy.
However, in a blockchain system, where the nodes are rational and individually maximizing their expected payoff, for any recommended parameters, the level of reward needs to be high enough to ensure existence of an equilibrium with a consensus outcome. At the same time, no level of reward can assure an equilibrium with a consensus outcome. This is because with rational nodes, there always exists the gridlock equilibrium in which non-Byzantine nodes discard all preplay communications and do not commit to \texttt{message}, while such a situation does not occur with honest nodes.

For a fixed interior communication environment, Theorem~\ref{maintheorem} shows how the required reward depends on $p$. The condition is satisfied at lower $R$ when $p$ is close to $1/2$, because the two information classes $z=1$ and $z=0$ then carry similar evidence about whether the leader is rational. When $p$ is close to one, a node that does not receive the leader's \texttt{message} puts high probability on the leader being Byzantine and therefore requires a large reward to commit; when $p$ is close to zero, the analogous problem arises for a node that does receive the leader's \texttt{message}. Whether a protocol designer can choose $p$, rather than merely face it as a network reliability parameter, depends on the implementation. Under a message-loss interpretation, $p$ is a property of the communication environment. Under a randomized-gossip or sampling interpretation, $p$ may be partly under protocol control.

In contrast, when $p=1$, reward could be even lower as it needs to only satisfy one condition --- to incentivize the node to commit when $z=1$. Note that while an equilibrium with a consensus outcome with $p=1$ exists even with $q=0$, i.e. no forwarded messages,\footnote{
In this equilibrium, all rational backups who receive $\texttt{message}$ from the leader and observe no evidence of leader equivocation immediately commit, while those who do not receive $\texttt{message}$ from the leader or observe evidence of leader equivocation immediately choose not to commit.
} such peer communication is necessary when $p<1$. This is because with no peer communication a positive mass of rational nodes would not receive any \texttt{message} and thus could never commit.

\section{Further Discussions}
\label{section:discussion}

Our model has made many abstractions to highlight its key insight.
This section further expands on various important conceptual issues including equivocation, forks, and multiple views.

\subsection{Robustness to Equivocation}\label{sub:equivocation}

In the literature, Byzantine behaviors typically also include equivocation, that is, a Byzantine node sending different \texttt{messages} to peer nodes even when the protocol stipulates sending a unique one. Specifically, equivocation in our setup would take the form of a Byzantine leader simultaneously sending two conflicting messages (\texttt{message} and \texttt{message}') to different backup nodes.

While equivocation gives Byzantine nodes more power to disrupt consensus, it does not change the consensus outcome in our model.
This can be reasoned in both the case in which the leader is Byzantine and the case in which the leader is rational as follows: In the first case, when the leader is Byzantine, introducing equivocation cannot improve the chance of consensus;\footnote{This is because equivocation can always be detected through the presence of digital signatures in all \texttt{messages} sent, immediately leading to ``not commit'' decisions by rational backups and thus consensus failure. Alongside the digital signatures in all \texttt{messages} sent, peer communication in our protocol also plays an important role in equivocation detection. Indeed, if the leader equivocates and sends two different \texttt{messages} (with the leader's signature) to two different rational backups, the discrepancy will be detected after the two backups have forwarded their respectively received \texttt{messages} from the leader to each other.} it cannot make it worse either because Byzantine leader can always disrupt consensus even without the possibility of equivocation -- thus no more harm can be done even when enhancing the Byzantine leader with the additional ability to equivocate.
In the second case, since a rational leader would never choose to equivocate (as otherwise it would be detected through digital signatures and peer communication and lead to consensus failure which hurts the rational leader himself), the possibility of equivocation is void when the leader is rational.
Therefore, allowing Byzantine nodes to equivocate would not affect outcomes in our model.

\subsection{Robustness to the Presence of Honest Nodes}\label{sub:honest_nodes}

Our model assumes that all non-Byzantine nodes are rational, that is, they all behave to maximize their payoffs. In practice, it is also possible that not all non-Byzantine nodes are rational, and some of them may indeed behave like ``honest'' nodes, in that they loyally follow prescribed strategies and do not deviate. The presence of ``honest'' behavior can be rationalized when the protocol-stipulated strategies are written in some default software, so that deviations may require additional modifications to the software, for which nodes may either have little expertise or limited attention.

The main equilibrium analysis is robust to the presence of such honest nodes. Suppose that a positive measure of non-Byzantine nodes are honest and follow the same prescribed behavior as in a candidate equilibrium of the baseline model: they communicate according to the fixed environment \((p,q)\) and use the candidate commit rule. To check whether the candidate remains an equilibrium, we still only need to verify that each rational node has no profitable deviation, taking the behavior of all other non-Byzantine nodes as given. Since honest nodes follow the prescribed behavior by assumption, they do not weaken the incentives of rational nodes to use the candidate commit rule. The posterior calculations and the reward-cost conditions derived above therefore continue to discipline rational nodes' commit decisions.

Honest nodes can also serve as a coordination device. If a publicly announced protocol is followed by a positive measure of honest nodes, it gives rational nodes a focal commit rule. This does not eliminate the gridlock equilibrium: if rational nodes expect other rational nodes not to commit, an atomistic rational node still cannot create consensus alone. But in the extended setting in which rational nodes may choose communication intensities, a protocol followed by honest nodes can help select among equilibria with consensus outcomes. A rational node that tries to coordinate on a different communication pattern risks producing local histories under which honest nodes do not commit, causing consensus failure and exposing committers to the cost \(c\).

\subsection{Forks}\label{sub:forks}

Given the well-known double-spending problem, preventing forks
is at the core of any blockchain system. This section explains how forks manifest within our setup.

First, we note that forks may have different meanings in BFT consensus-based and Nakamoto consensus-based systems.
A widely held view is that in BFT protocols, forks never happen because nodes will never change a committed decision, and they only commit when they are sure that other nodes either have committed or will commit to the same value (the BFT literature refers to this property as safety). On the other hand, forks can always happen in Nakamoto consensus-based systems like Bitcoin because nodes in Nakamoto consensus never reach the type of strong consensus required by BFT protocols; rather nodes only reach ``asymptotic'' consensus, in that the probability of any blocks being overturned is never zero, but only decreases exponentially over time.

As a result, the literature also interprets forks differently: It may describe a situation where some but not all rational nodes commit to a certain \texttt{message} while the remaining rational nodes do not, and such an interpretation of forks is captured in our framework by the probabilistic ``bad'' commit decision (when the leader is Byzantine) and penalty $-c$;
It may also describe a situation where a Byzantine leader sends different \texttt{messages} to rational nodes who therefore commit to different \texttt{messages} (by following their equilibrium strategies), and our model does not consider this possibility because allowing a Byzantine leader to send different \texttt{messages} does not change our results (as shown in the previous section);
Forks may also refer to all rational nodes agreeing to revise certain history, and this possibility can be accommodated within our framework by expanding the \texttt{message} space to include ``removing certain history'' as a specific message.\footnote{\cite{biais2019blockchain} study this type of fork by multiplicity of equilibrium outcomes in settings of Bitcoin-like proof-of-work blockchains, which they call ``annihilation of certain history.''}
Finally, the DAO-type of forks that result in two coexisting chains is ruled out by assumption, as we assume that nodes get positive payoffs if and only if the consensus is unanimous.\footnote{This assumption is related to some established results in the literature. For example  \cite{saleh2021blockchain} shows that the notorious ``nothing-at-stake'' problem of proof-of-stake (PoS) blockchains is resolved if nodes get higher payoffs when under a unanimous consensus than when multiple branches coexist. The payoff in \cite{saleh2021blockchain} comes from the price of coins -- it is assumed that the coin price drops when multiple branches are perpetuated.}

\subsection{Uncertainty, Risk, and Ambiguity Aversion}

Our framework combines ambiguity aversion and expected utility: Rational nodes are ambiguity averse over Byzantine actions, but form expectations over whether the leader is rational or Byzantine. This assumption is crucial for obtaining a successful consensus on $\texttt{message}$. If we instead assume that rational nodes are also ambiguity averse about whether the leader is rational, then the consensus on $\texttt{message}$ will always fail (that is, only the gridlock equilibrium exists). This is because every rational node who receives $k$ $\texttt{messages}$ always deems the following worst case scenario to be possible: 1) The leader is Byzantine and 2) Byzantine nodes' strategy profile falls within $\mathcal{B}^1(k)$ or $\mathcal{B}^0(k)$. Thus, a rational node would always choose not to commit.
One reason why the consensus on $\texttt{message}$ always fails in our model under full ambiguity aversion is that we do not allow for the possibility of replacing potentially Byzantine leaders. Such leader replacement processes are called ``view changes'' in traditional BFT protocols, and the next section discusses this possibility.

\subsection{Robustness to Alternative Consensus Requirement}
\label{sec:threshold.consensus}
In the traditional BFT literature, consensus always refers to the requirement that all non-Byzantine nodes commit. Indeed, all non-Byzantine nodes committing is an immediate implication of the “safety” requirement in established traditions of Byzantine fault tolerance protocols.\footnote{Indeed, we are not aware of any traditional BFT protocols that define consensus as allowing some non-Byzantine nodes to do not commit.}
On the other hand, the concept of ``consensus'' tends to be more fluid for economists. For example, economists may very well be interested in the possibility of defining consensus by only requiring a fraction $\gamma<1$ of rational nodes (rather than all of them) commit; this tradition is related to the ``critical'' threshold of regime change in the global games literature \citep{morris2003global}. Such threshold consensus is relevant in existing economic treatments of BFT \citep{auer2021permissioned}, as they implicitly assume a voting machine which aggregates the votes in a centralized way to determine ``consensus.'' In the absence of such a centralized voting machine, as in the traditional BFT literature in computer science with nodes relying purely on local information, it is not clear how to operationalize such threshold consensus. Although we feel strongly that we should follow the BFT literature tradition in developing economic models for consensus, in this section we nevertheless explore the possibility of redefining consensus (of lowering the ``bar'' for consensus) to help bridge the two fields on economics and BFT literature in computer science.

Fortunately, even if we break away from the literature tradition and refine consensus (of requiring only a fraction of non-Byzantine nodes commit), all of our results in the paper remain unchanged with this alternative definition. A high-level intuition is that Byzantine nodes are powerful enough so that they can always collude to lead to less than an arbitrary number of rational nodes to commit. Therefore, all of our results remain robust under this alternative definition of consensus.

To further elaborate, we first note that Lemma \ref{lemma_inference_about_leader}, \ref{lemma_inference_about_others}, and \ref{worst_P} only involve player strategies but not the definition of consensus, so they do not change if we redefine consensus. The proof of Lemma \ref{lemma:B.not.commit} is also unaffected by the change of definition. To see this, we can repeat the same inductive reasoning given right after Lemma \ref{lemma:B.not.commit} as follows:
First, when a backup receives any number within $[0,f)$ of $\texttt{messages}$ (the red region), we argue that if she believes that the leader is Byzantine, then she finds it possible that \textit{other} rational backups receive no $\texttt{messages}$ by Lemma \ref{lemma_inference_about_others}. In our setting with ambiguity averse agents, the worst case scenario is that all rational backups receive no $\texttt{messages}$ and therefore do not commit. And, this holds for the setting with modified consensus $\gamma\in (0,1)$, as all rational backups not committing is ``worse'' than \textit{$1-\gamma$} fraction of rational backups not committing. Therefore for any $\gamma>0$, any rational and ambiguity averse backup receiving $[0,f)$ $\texttt{messages}$ will find it optimal to not commit.
The logic for all the other inductive steps in the proof of
Lemma \ref{lemma:B.not.commit} is exactly the same. Taking steps further, notice that since
Lemma \ref{keylemma} and Propositions \ref{coro:E=S} and \ref{prop:other.p} all directly build on Lemma \ref{lemma:B.not.commit}-\ref{worst_P}, they all remain intact, and so does Theorem \ref{maintheorem} that summarizes them (the same argument applies to the endpoint-$p=1$ results in Appendix \ref{section:pone} and to Theorem \ref{thm:endogenous} in Appendix \ref{section:endogenous}). In sum, none of the results in our paper are affected by changing the conditions for consensus.

Overall, our finding is robust to alternative definitions of consensus (even though such alternative definitions do not line up with the literature tradition). Again, we point out that the alternative consensus definition (only requiring a fraction of rational nodes to commit) deviates significantly from the traditions in the BFT literature. Therefore, we caution readers that the reasoning here is merely a mathematical exercise that aims to further illustrate the intuition behind our main results and to help bridge economics and the BFT literature, and therefore should not take this as an alternative definition of consensus unless they are willing to completely go away from decades of literature on Byzantine fault tolerance protocols.

\subsection{Destructive Byzantine Agents}\label{sec:destructive}

In this paper, we focus on
the setting with rational nodes that are ambiguity averse
and worry
about the worst-case strategies of Byzantine players that can potentially take any actions. What if we follow a more traditional game theoretical approach, where Byzantine nodes have an objective of preventing consensus, that is, of minimizing the probability of reaching consensus?

For the purpose of this discussion, we call such players Destructive nodes $D$ (as opposed to Byzantine nodes $B$). Following the tradition of BFT literature, we assume that these Destructive players can perfectly coordinate, and therefore from now on we group them together and treat them as one player $D$. Our goal is not to offer a full analysis; instead, we construct one equilibrium with Destructive agents to illustrate the difference from Byzantine
agents in a stark way. We therefore present the main results here while leaving details to Appendix \ref{AppendixSection:Destroying}.

Consider a set of possible strategies for $D$; they do not need to be symmetric; for example, $D$ can target some rational nodes with more forwarded \texttt{messages} than other nodes. It is easy to see that $D$ can assure that the consensus fails when it is the leader. Whatever are the commit sets $\mathcal{E}^0$ and $\mathcal{E}^1$, the Destructive leader can assure that a positive measure of rational nodes receives \texttt{messages} outside of that range. In fact, $D$ can simply not send any message. Once $D$ is playing such a strategy, there is no beneficial deviation for $D$ when it is a leader.

When the leader is rational, rational nodes who received \texttt{messages} consistent with a rational leader (i.e., $\left\{z,k\right\}\in\mathcal{I}^R$) commit if and only if $\mathbb{E}[u_i(commit, A^*_{-i})| d, \{z,k\}]\geq 0$ for all $i$. That is,
\begin{align}
   & \forall_i\, \forall_{\{z,k\}\in\mathcal{I}^R} \quad \mathbb{P}_i(\mathcal{R}|d, \{z,k\})\, R +
	\Big(1 -
	\mathbb{P}_i\big(\mathcal{R}|d, \{z,k\}\big) \Big)
	\left(-c \right) \geq 0 \notag\\
 \iff & \min_{i,\,\{z,k\}\in\mathcal{I}^R} \, \mathbb{P}_i\big(\mathcal{R}|d, \{z,k\}\big)\, (R +c) -c\geq 0. \label{commit0}
\end{align}

Now we show that an equilibrium with a consensus outcome under
$D$ could exist even when it does not exist under ambiguity
aversion towards Byzantine adversaries. Consider for example
$D$'s strategy that involves not sending any messages when it
is the leader, and the same equilibrium set
$\mathcal{I}^R=\mathcal{I}^0\cup\mathcal{I}^1$ as given in
\eqref{eq:partition}. In such a case, no node receives any
messages when the leader is Byzantine (which assures that
consensus fails), and they receive \texttt{messages} in
$\mathcal{I}^R$ when the leader is rational.
This equilibrium construction relies on a particular
specification of off-equilibrium beliefs. At an off-equilibrium
information set inside $\mathcal{I}^R$, a rational node
attributes the unexpected communication outcome to a deviation
by Destructive backups when the leader is rational, rather
than to a deviation by the Destructive leader. Together with
Bayesian updating on the equilibrium path, these beliefs imply
that the posterior probability of the leader being rational is
one at every information set in $\mathcal{I}^R$.
Thus, condition \eqref{commit0} becomes $R\geq 0$, and an
equilibrium with a consensus outcome exists for any positive
reward. There is no profitable deviation for $D$.

At the same time, under ambiguity aversion towards a Byzantine adversary, existence of an equilibrium with a consensus outcome requires at least $R\geq \frac{f}{n-f} c$, by Theorem \ref{maintheorem} and Corollary \ref{cor:pone} (the bound is attained at the endpoint $p=1$; interior $p$ requires strictly more). Thus, for $R<\frac{f}{n-f} c$ there exists equilibrium with a consensus outcome with $D$, but not so under ambiguity aversion. Therefore, ambiguity aversion towards a Byzantine agent is not equivalent to facing a Destructive agent seeking to minimize the probability with which the system achieves consensus. The difference is rooted in the role of equilibrium beliefs.
When facing a Destructive adversary, a particular choice
of off-equilibrium beliefs can discipline deviations from
equilibrium strategies. Under ambiguity aversion, in contrast,
rational nodes must consider every feasible Byzantine strategy
consistent with their local information, so such deviations
cannot be ruled out through a choice of off-equilibrium beliefs. This analysis also illustrates that our economic setting with ambiguity averse agents is closer to the studies on consensus in the computer science literature, e.g., \cite{lamport1982byzantine, castro1999practical}, etc., in which non-Byzantine nodes all care about consensus under all possible scenarios, including the worst-case one.

\subsection{Future Directions}\label{sub:multipleviews}

We close the section discussing a few future research directions for our framework.

\paragraph{Multiple views}

Consensus formation in general features a safety-liveness trade-off: If nodes are too aggressive with their commit decisions, they tend to commit prematurely, creating inconsistent commit decisions across nodes and leading to a safety failure. On the other hand, if they are too cautious, they tend to be indecisive, causing the protocol to get stuck and leading to a liveness failure. BFT protocols in the computer science literature are thus designed to strike the right balance between being neither too aggressive nor too cautious, and achieve safety and liveness simultaneously.
As a part of not being too aggressive, BFT protocols typically feature a \textit{view-change} process, so that when local information is not adequate to justify a commit decision, nodes do not simply deem the consensus on $\texttt{message}$ as have failed, but rather replace the leader and play the consensus game again. As the consensus game is repeatedly played, under a ``partial synchrony'' assumption, consensus on $\texttt{message}$ will be reached within an adequate time after GST.\footnote{Although GST's arrival may not be common knowledge so the consensus game may have to be played forever --- A partial synchrony network assumes that GST will arrive at an unknown future time, after which $\alpha=1$. This fact together with \textit{view-changes} ensures all honest nodes know that some future leader (potentially after many view-changes) is non-Byzantine.}

The model we have analyzed is effectively a consensus game with one view. Recall from Remark \ref{remark:noCS} that in our one-view game there is no equilibrium --- under any parameters --- in which consensus is achieved in every contingency, and that the obstacle is informational rather than monetary: without a view-change mechanism to detect and replace a Byzantine leader, such a leader can always induce failure in some contingency, and no choice of payoff parameters can prevent this. While implementing view changes in our setting would be highly complex (it would involve a nested consensus problem to decide whether the leader is Byzantine), doing so could in principle yield a protocol in which consensus is always achieved even under rational incentives --- a potentially important result that we leave for future work. More broadly, a fruitful future research direction is to investigate whether a repeated game (without a deterministic end) that explicitly models view changes may obtain nontrivial consensus (i.e. non-gridlock equilibrium) outcomes even with full ambiguity aversion. Explicit modeling view-changes may also accommodate additional directions for future research, as we further explain below.

\paragraph{Multiple rounds of communication}

Our current model restricts attention to one round of peer communication, although many BFT protocols do feature several rounds. Intuitively, a key friction in consensus protocols is that each node has to make decisions based on only local information learned from communication. While more rounds of communication give nodes more local information and tend to help with consensus in traditional BFT protocols without strategic incentives, it is less obvious with rational nodes as more rounds also increase the space of strategic actions and thus the complexity of ``global'' information. Therefore, while incorporating more rounds would significantly increase the complexity of the strategic space, especially as nodes update their beliefs about the rationality of others, the approach developed in our current model will still be useful for future research to explore how additional rounds of communication may impact equilibria with consensus outcomes.

\paragraph{Uncertain number of Byzantine nodes}

Our analysis treats the Byzantine mass $f$ as commonly known. This is a useful benchmark: it isolates the paper's main economic mechanism, because the local message count is then used only to discipline beliefs about the leader's type and about other rational nodes' information sets, rather than also being a signal about the adversarial environment itself. In practice, however, the number of Byzantine nodes may not be known in advance --- an issue that is especially relevant for permissionless blockchains, where free entry and exit can result in an uncertain number of adversarial nodes. Extending the model to a random $f$ would introduce an additional inference channel: the same local count $k$ that a node uses to assess whether her information is consistent with a rational leader would also convey information about the realized Byzantine mass, so worst-case posteriors and commit rules would have to be jointly optimal against both sources of uncertainty. In this respect, our fixed-$f$ setting also differs from \mbox{\cite{amoussou2024committee}}\hskip0pt, whose model features a random number of adversaries; there, however, nodes share a common information set, whereas in our model the local-information friction at the heart of the mechanism would interact non-trivially with learning about $f$. We provide some preliminary results in Appendix~\ref{sec:uncertain.f}, but view a full analysis of consensus formation with an uncertain Byzantine mass as an important direction for future research.

\paragraph{Analogy with email games}

An interesting direction is to probe potential analogies between our setup with that in an ``email'' game (\cite{rubinstein1989electronic}), which is an interesting application of ``almost common knowledge'' and closely connects to the global games literature. More specifically, in the email game with expected utility, if the game has to stop after a (commonly known) finite number of rounds, coordination fails probabilistically; while if the game repeats indefinitely, then coordination definitely fails. Our current setup of one view corresponds to a finite period game, while allowing view-changes as in the computer science literature corresponds to an infinitely repeated game. This seems to suggest that the commonly used setting in computer science may feature an equilibrium outcome that ``coordination always fails,'' once the nodes behave as rational economic agents do. That said, the leader replacement feature of ``view changes'' in standard computer science settings but not in the email game may help coordination in this dynamic system.\footnote{Our paper also assumes ambiguity-averse preferences, represented by max-min expected utility
over multiple priors, whereas \cite{rubinstein1989electronic} studies standard expected utility. The role of
ambiguity aversion in a dynamic multi-view setting is therefore a separate question.}

\paragraph{Equivocation}

Finally, one may explicitly consider equivocation in an expanded framework with view changes. Although we have explained in Section \ref{sub:equivocation} that in the baseline model of our current setup, introducing equivocation (i.e. $\texttt{message}$ and $\texttt{message}'$) does not change the consensus outcome, this conclusion may be revised when multiple views are introduced. This is because with view changes, a previous leader who equivocates may have nodes inherit different values in a new view, complicating the consensus process.

\paragraph{{Richer interpretations of the value $R$}}

Future directions could also consider more complicated, content-dependent payoffs. In blockchain applications, some MEV opportunities increase the private value of successful agreement on the current \texttt{message}; such benefits can be captured in reduced form by a higher $R$. Other MEV opportunities create a different incentive: a validator may prefer that the current leader's block fail so that the opportunity can be captured in a later slot. That motive is not captured by varying $R$ alone; it requires continuation payoffs from delay, censorship, or replacement of the current \texttt{message}.

\section{Conclusion} \label{section:conclusion}

While BFT protocols have been proposed for applications in blockchains powered by multiple self-interested parties, challenge arises as traditional BFT protocols stipulate ``honest'' behaviors, leaving no room for incentives analysis.
In this paper, we provide a framework to analyze the incentives of the nodes in maintaining a reliable distributed ledger: We model rational nodes as being ambiguity averse to Byzantine strategies, and focus on frictions such as peer-to-peer information transmission and local information-based commit decisions. Our baseline model treats the communication environment as a pair of exogenous network parameters, which concentrates the strategic analysis on the commit decision --- the part of the problem where explicit payoffs and incentives matter most. Endogenizing communication choices, adding non-forwarding penalties, and moving to a finite number of pivotal nodes all leave this central commit-stage logic intact.

We show that accounting for non-Byzantine nodes' rational incentives gives rise to multiple equilibria in the BFT consensus game. There always exist gridlock equilibria, in which no new information is added to the blockchain. When individual payoffs from achieving consensus are large enough, there may also exist a variety of equilibria in which consensus on new information is achieved. These equilibria differ in nodes' messaging and committing strategies. Furthermore, in some cases consensus may be achieved at a lower cost if the protocol prescribes a lower probability of sending messages. At the same time, no equilibrium of our one-view game achieves consensus in every contingency: without a view-change mechanism, a Byzantine leader can always induce failure, and this limitation is informational rather than monetary.

Our model focuses on one aspect of the block, which is the private value to validators including protocol-based reward, transaction fees, and some components of MEVs. We abstract away many other practically relevant issues regarding the content of block, an important topic studied by \cite{amoussou2024committee} who explicitly model the rational nodes' validation incentives (potentially under a non-trivial verification cost). Relaxing this issue, and allowing for multi-round communication, are important directions for future research.

While BFT protocols in the traditional computer science literature do not need to consider equilibrium multiplicity thanks to the ``honest'' node assumption, the design of blockchain applications that rely on independent parties to maintain shared ledgers has to take these concerns into account.
As our model incorporates rational incentives yet stays close to existing assumptions in traditional BFT protocols, we provide a framework for future work on the strategic analysis of distributed consensus protocols.

\appendix
\section*{\huge Appendix}

\setcounter{theorem}{0}
\renewcommand{\thetheorem}{A\arabic{theorem}}

\section{Details for the Endpoint Case $p=1$}
\label{section:pone}

The main text focuses on the interior case $p\in(0,1)$, the empirically natural case under the message-loss interpretation of the communication parameters. This appendix analyzes the endpoint $p=1$, in which a rational leader's \texttt{message} reaches every backup --- the case closest to the tradition of the CS literature. The endpoint is qualitatively different from the interior case and should not be obtained by taking the limit $p\to1$: for every $p<1$, a positive measure of rational backups fails to receive the leader's \texttt{message} even when the leader is rational, so the information sets with $z=0$ must satisfy their own incentive constraint. Exactly at $p=1$, however, $z=0$ no longer occurs on the rational-leader path, and that constraint disappears altogether.

Since only \(z=1\) occurs on the
rational-leader path, and the set of information pairs consistent with a rational
leader at $p=1$ is $     \mathcal{I}^R(1,q)=\{(1,k): k\in S(1,q)\}$, where $
    S(1,q)=[(n-f)q,\,(n-f)q+f]$. This extends Lemma~\ref{lemma_inference_about_leader} to the endpoint.

When a rational backup receives messages outside $\mathcal{I}^R$, she knows that the leader is Byzantine. Then typically, she does not commit, per Lemma~\ref{lemma:B.not.commit} --- except when $p=1$ and she receives exactly $k=(n-f)q+f$ \texttt{messages}, but none from the leader. In that case, the backup knows that the leader---even if he is Byzantine---must have sent the $\texttt{message}$ to everyone (this is the only possibility for her to receive $k = (n-f) q + f $ $\texttt{messages}$).In other words, in this situation even if the leader is known to be Byzantine, the rational backup with $k = (n-f) q + f $ $\texttt{messages}$ still infers from her own knowledge that the leader has been behaving like a rational leader, and does not automatically lead to no-commit decision. Stated formally in the corollary below, it extends Lemma~\ref{lemma:B.not.commit} to the endpoint, and directly follows from the proof of that lemma.

    \begin{corollary}\label{cor:not.commit.p1}
        For $p=1$ and $q\in(0,1]$, a rational backup who knows the leader is Byzantine does not commit \texttt{message}, except for the case in which she receives exactly $k=(n-f)q+f$ and $z=0$.
    \end{corollary}

\noindent Corollary~\ref{cor:not.commit.p1} says that if a non-Byzantine leader is expected to send \texttt{message} for sure, a node who knows the leader is Byzantine refuses to commit --- with one exception. If she receives the largest number of messages that is physically possible, then the leader, although Byzantine, must have behaved exactly like a rational one and sent his message to everyone; in that one situation her knowledge that the leader is Byzantine no longer automatically implies staying out.

Next, we state the commit sets, extending Proposition \ref{coro:E=S} to the endpoint.

\begin{proposition}[Commit sets when $p=1$]\label{prop:E=S:pone}
	In a symmetric equilibrium with a consensus outcome with $p=1$ and $q\in(0,1]$, we have $\mathcal{E}^1=\mathcal{S}(1,q)$ and $\mathcal{E}^0=\{(n-f)q+f\}$.
\end{proposition}

The proof is contained in the proof of Proposition \ref{coro:E=S} in Appendix \ref{sec:proof.prop1}, which covers both the interior case and the endpoint. Specifically, the singleton set $\mathcal{E}^0=\{(n-f)q+f\}$ reflects the edge case identified in Corollary~\ref{cor:not.commit.p1}: a backup who does not receive the leader's \texttt{message} at $p=1$ knows the leader is Byzantine, yet if she receives the maximum possible measure $(n-f)q+f$ of \texttt{messages}, she can infer that the leader --- even though Byzantine --- must have sent \texttt{message} to everyone; almost all rational backups then hold information in $\mathcal{I}^1$ and commit, so she commits as well.

\begin{proposition}[Existence when $p=1$]\label{prop:existence.1}
	There exists a symmetric equilibrium with a consensus outcome with $p=1$
	if and only if
	\begin{equation}\label{eq:cond.1}
	\frac{f}{n} (-c) + \frac{n-f}{n} R \geq 0.
	\end{equation}
\end{proposition}
\begin{proof}
	To show the existence of an equilibrium, we will show that under condition~\eqref{eq:cond.1},  for any rational node~$i$ if all other nodes $j\neq i$ commit to $\texttt{message}$ if and only if they have information set in $\mathcal{I}^1$ or $\{z,k\}=\{0,(n-f)q+f\}$, then $i$ also finds it optimal to commit to $\texttt{message}$ if and only if she has information set in $\mathcal{I}^1$ or $\{z,k\}=\{0,(n-f)q+f\}$.

	Consider a rational node~$i$ with commit-stage information set in $\mathcal{I}^1$. By  Lemma~\ref{worst_P} and Lemma~\ref{keylemma}, her utility from committing $\texttt{message}$ if all other nodes commit to $\texttt{message}$ is $$\min_{B\in\mathcal{B}} \mathbb{E}[u_i(commit, A^*_{-i})| B, \mathcal{I}^1]  =\frac{n-f}{n}\, R - \frac{f}{n}\,c.$$
	And~$i$'s best response is to commit to \texttt{message} if and only if condition~\eqref{eq:cond.1} holds.
	For $\{z,k\}=\{0,(n\!-\!f)q+f\}$, the expected utility from committing is $R$. But since a positive measure of rational nodes have information set in $\mathcal{I}^1$, node~$i$ does not commit unless condition~\eqref{eq:cond.1} holds.
\end{proof}

When $p=1$, a rational leader's $\texttt{message}$ reaches every backup, so failing to receive the leader's $\texttt{message}$ reveals a Byzantine leader, and only one incentive constraint remains: a node who received the leader's $\texttt{message}$ together with a consistent count of confirmations must prefer to commit at the worst-case posterior $(n-f)/n$ that the leader is rational. Condition \eqref{eq:cond.1} states exactly this requirement, and it is weaker than condition \eqref{eq:cond.other.p}. Note also the discontinuity at the endpoint: as $p\to1$ from below, the worst-case posterior after $z=0$ goes to zero and the $z=0$ constraint in Proposition \ref{prop:other.p} becomes impossible to satisfy, whereas exactly at $p=1$ the $z=0$ information set no longer occurs on the rational-leader path and its constraint disappears altogether.

Combining the two results gives the endpoint analogue of Theorem \ref{maintheorem}
, stated as Corollary~\ref{cor:pone} in the main text.

\section{Details for Endogenous Communication}
\label{section:endogenous}

The main text takes the communication parameters $p$ and $q$ as exogenous primitives of the network environment and concentrates the strategic analysis on the commit decision. This appendix verifies that doing so does not alter the paper's central
commitment mechanism. When \(p\) and \(q\) are added back to the strategy space, the same reward--penalty inequalities determine whether rational nodes are willing to commit at information sets consistent with a rational leader, while communication intensities are only \textit{weakly} selected in equilibrium --- the reason being that, in a continuum with costless communication, an individual backup's forwarding decision has measure zero and cannot change other nodes' information or her own payoff. This weak selection is precisely why the main analysis treats $p$ and $q$ as exogenous communication primitives.\footnote{We thank an anonymous referee and the Associate Editor for pushing us to think more deeply about the determination of $p$ and $q$, including the effects of forwarding costs and non-forwarding penalties analyzed in Section \ref{subsec:costpenalty} below, and the editor for separating communication decision from commit decision.}

Formally, a rational node $i$'s extended action is $\tilde{a}_i \equiv (p_i,q_i,\tilde{C}_i)$ within the extended action space $\mathcal{A}^{ext} \equiv [0,1]^2\times\{\text{commit}, \text{not commit}\}$, where $p_i\in[0,1]$ denotes node $i$'s probability of sending \texttt{message} to each backup in an i.i.d.\ fashion when being a leader, and $q_i\in[0,1]$ denotes node $i$'s probability of forwarding \texttt{message} to each other peer node in an i.i.d.\ fashion when being a backup who has received $\texttt{message}$ from the leader (a backup cannot forward a \texttt{message} without receiving one). We again restrict attention to symmetric equilibria.

\begin{definition}[Symmetric perfect Bayesian equilibrium with endogenous communication] \label{def:eqm:endog}
	A symmetric equilibrium of the extended game consists of a profile of rational nodes' strategies $\{\tilde{a}_i^*\}_{i}$ and beliefs over whether the leader is Byzantine or not, so that $\forall i$, $\tilde{a}_i^*=\{p,q,\tilde{C}\}$ where
	\begin{enumerate}
		\item a rational leader sends \textup{$\texttt{message}$} to each backup with probability $p\in[0,1]$;
		\item a rational backup who receives \textup{$\texttt{message}$} from the leader forwards it to each other backup with probability $q\in[0,1]$;
		\item a rational node commits to \textup{$\texttt{message}$} if and only if she receives
		\begin{enumerate}
			\item  $k\in\mathcal{E}^1\subseteq [0,n]$ \textup{$\texttt{messages}$}, with one from the leader, or
			\item $k\in\mathcal{E}^0\subseteq [0,n]$ \textup{$\texttt{messages}$}, and none of which is from the leader,
		\end{enumerate}
		that is, \mbox{$\tilde{C}(z,k) = \left\{\begin{array}{lc}
		\text{commit}, & \text{if }k\in\mathcal{E}^z \\
		\text{not commit}, & \text{if } k\not\in\mathcal{E}^z
		\end{array} \right. \quad \text{ for } z \in\{0,1\}.$
}\end{enumerate}
	Given other rational nodes' equilibrium strategies $\tilde{A}^{*}_{-i} \equiv \{\tilde{a}^{*}_j\}_{j \neq i}$\,,
strategy	$\tilde{a}_i^*$ maximizes $i$'s multiprior expected utility
	\begin{equation}
	\label{epsilon_contamination_in_equilibrium_endog}
	a_i^* \in \mathop{\arg\max}_{a_i\in\mathcal{A}^{ext}} \,\mathbb{E}\left\{ \min_{B\in\mathcal{B}} \mathbb{E}[u_i(a_i,\tilde{A}^{*}_{-i})|B, I_i]\right\},
	\end{equation}
	where the expected utility is based on $i$'s belief over whether the leader is Byzantine as well as the realizations of $A_{-i}^*$ consistent with Bayesian updating given any Byzantine strategy profile $B$.\footnote{For strategies $B$ that are ``inconsistent'' with $I_i$, i.e., $\mathbb{P}(B|I_i)=0$, we follow the convention of $\mathbb{E}[u_i(a_i,\tilde{A}^{*}_{-i})|B, I_i]=+\infty$.}
\end{definition}

To characterize the equilibria of the extended game, we need to identify which $p$ and $q$ can be sustained once they are treated as choices. The candidate strategies $p$ and $q$ are evaluated by the nodes knowing how they could impact the number of \texttt{messages} sent and the commit strategies afterwards. For a candidate equilibrium with $p=1$, any $q\in(0,1]$ can be sustained when the existence condition \eqref{eq:fixedpq.one} of Corollary \ref{cor:pone} is satisfied. Neither the leader nor the backups have incentives to deviate. To see this, a rational node chosen as the leader knows that if he deviates to lower $p_i<1$, a positive measure of backups would end up with $z=0$, and not commit. Thus the leader's payoff would be strictly lower than $R$. For backups, since each backup is of measure 0, the deviation from $q$ would not impact anyone's utilities, including her own. Thus, a profitable deviation is not possible.

The logic for the continuum of equilibria with $p\in(0,1)$ follows similarly. Neither the leader nor the backups have incentives to deviate from $p$ and $q$. Intuitively, if rational nodes expect the rational leader to only send to $p\in(0,1)$---say, half---of the nodes, then sending more than half actually reveals that the leader is Byzantine. The leader understands that he could end up spoiling consensus by deviating from $p$, and therefore in equilibrium it is strictly optimal to follow the prescribed equilibrium strategy.

Based on the above analysis, we obtain the following complete equilibria characterization as stated in Theorem~\ref{thm:endogenous} in Section~\ref{section:endogenous.main}.

Comparing Theorem \ref{thm:endogenous} with Theorem \ref{maintheorem} confirms the connection claimed in the main text: the set of communication parameters $(p,q)$ that support an equilibrium with a consensus outcome is \textit{identical} in the two games (note that condition \eqref{eq:cond.other.p}, equivalently \eqref{eq:fixedpq.interior}, holds exactly when $p \in \left[ \frac{f c}{(n-f) R}, 1- \frac{f c}{(n-f) R} \right]$). Every equilibrium of the baseline game given $(p,q)$ induces an equilibrium of the extended game with the same commit strategies and the same $p$ and $q$, and conversely. In this precise sense, treating $p$ and $q$ as exogenous involves no loss for the commit-stage analysis. (The statement above excludes the forwarding endpoint $q=0$: as noted in Section \ref{section:discussion_implications}, at $p=1$ a knife-edge equilibrium with a consensus outcome exists even with $q=0$, in which commit decisions rely solely on the leader's $\texttt{message}$; it, too, survives in the extended game, though it is fragile to any additional delivery failure at the leader-message stage.)

The theorem also separates two issues. The first is the commit decision: when are rational nodes willing to commit after seeing local evidence consistent with a rational leader? This part is unchanged from the baseline. The second is the communication decision: which $p$ and $q$ can be part of a symmetric equilibrium once they are treated as choices? Here the answer is \textit{weak selection}. A single backup has measure zero, so changing her own forwarding probability does not change the message count observed by other rational nodes and does not change whether consensus succeeds; absent forwarding costs or penalties, many values of $q$ can be sustained simply because the backup is indifferent. The choice of $p$ is different, because a leader is not atomistic with respect to her own sending: a leader may not want to deviate from an expected $p$ because doing so can make the realized communication pattern inconsistent with the commit rule and thereby cause consensus failure. But this does not say that validators intrinsically prefer $p<1$; it only says that, once a communication pattern is expected, deviating from it can spoil the consensus outcome. This equilibrium-consistency force is closely related to the coordination (strategic complementarity) logic that generates equilibrium multiplicity elsewhere in economics. Section \ref{subsec:costpenalty} shows how the analysis changes when communication behavior is made payoff-relevant through costs or penalties, and Appendix \ref{sec:finite} shows how it changes when nodes are pivotal in a finite-node setting.

\subsection{Forwarding Costs and Non-Forwarding Penalties}
\label{subsec:costpenalty}

We now use the extended game to evaluate two modeling ingredients that are natural candidates for disciplining communication behavior: private costs of forwarding, and penalties for failing to forward. The two turn out to have sharply different effects in the continuum, and potentially different with a finite number of nodes.

\paragraph{Forwarding costs.}
Since an atomistic backup is non-pivotal, a strictly positive per-message forwarding cost creates a stark free-riding force: a backup would rather save the cost and rely on the rest of the continuum to generate the same aggregate message counts.

\begin{lemma}[Forwarding costs eliminate consensus outcomes in the continuum]\label{lem:forwardcost}
Suppose each rational backup incurs a strictly positive private cost for each \textup{\texttt{message}} she forwards. Then in the extended game, no symmetric equilibrium with a consensus outcome in which rational backups forward with positive intensity ($q>0$) exists.
\end{lemma}
\begin{proof}
Suppose toward a contradiction that such an equilibrium exists, with prescribed forwarding intensity $q>0$. Consider a rational backup who has received the leader's $\texttt{message}$. Because she is atomistic, reducing her own forwarding intensity to zero changes neither the measure of $\texttt{messages}$ received by any other node (hence neither other nodes' commit decisions nor the consensus outcome) nor her own commit-stage information. The deviation therefore strictly saves forwarding costs while leaving all payoff-relevant outcomes unchanged, so it is strictly profitable --- contradicting equilibrium.
\end{proof}

\noindent Lemma~\ref{lem:forwardcost} says that if forwarding messages is even slightly costly, then no equilibrium with a consensus outcome that relies on peer forwarding can survive in the large-system benchmark. Since no individual node's forwarding makes any difference to the outcome, every node prefers to skip the cost and free-ride on everyone else's forwarding --- and once everyone reasons this way, the required communication unravels.

In other words, rather than helping select the canonical behavior $p=q=1$, forwarding costs in the continuum destroy \textit{all} equilibria with consensus outcomes that rely on peer communication: each node free-rides on others' forwarding, an economic force akin to the verifier's dilemma and to the free-riding channel in \mbox{\cite{amoussou2024committee}}\hskip0pt .\footnote{The only equilibrium with a consensus outcome that survives is the knife-edge one with $p=1$ and $q=0$, in which commit decisions are based solely on whether the leader's $\texttt{message}$ is received and no forwarding --- hence no forwarding cost --- ever occurs.} We emphasize that this stark conclusion is itself an artifact of atomistic non-pivotality: as the finite-node benchmark in Appendix \ref{sec:finite} shows, when each node is pivotal, strict forwarding incentives arise naturally and survive a range of strictly positive forwarding costs. Forwarding costs never \textit{create} incentives to forward, however --- in either setting they only work against consensus outcomes.

\paragraph{Non-forwarding penalties.}
By contrast, an observable penalty for failing to perform prescribed forwarding \textit{can} discipline communication in the continuum --- again through non-pivotality, but now operating in the opposite direction.

\begin{lemma}[Non-forwarding penalties select full forwarding]\label{lem:penalty}
Suppose a rational backup who receives the leader's \textup{\texttt{message}} is required to forward it to all peers and incurs an observable penalty $\lambda>0$ if she fails to do so. Then no symmetric equilibrium of the extended game with forwarding intensity $q<1$ survives: every rational backup who receives the leader's \textup{\texttt{message}} strictly prefers to forward to all peers. An analogous observable penalty on a rational leader's failure to broadcast selects $p=1$. Non-forwarding penalties do not, however, eliminate the gridlock equilibrium in commit decisions.
\end{lemma}
\begin{proof}
Since a backup is atomistic, her forwarding decision has no effect on the consensus outcome or on her own commit-stage payoff; forwarding to all peers avoids the penalty $\lambda>0$ at no strategic cost, so full forwarding is strictly optimal, eliminating any strategy profile with $q < 1$. The argument for the leader-side penalty is analogous. For the last claim: if every rational node expects all other rational nodes not to commit, an atomistic node still cannot create consensus by committing alone, so the gridlock commit profile remains an equilibrium --- non-forwarding penalties discipline communication behavior, while commit incentives are governed by the reward--penalty conditions of Theorem \ref{maintheorem}. The two instruments solve different parts of the problem.
\end{proof}

\noindent Lemma~\ref{lem:penalty} says that an observable fine for failing to forward makes every node forward to everyone: since forwarding is strategically costless for an individual node, avoiding the fine is a strict improvement, and the same logic applied to the leader makes him send to everyone. However, such penalties cannot eliminate gridlock --- they discipline how messages travel, but whether nodes are willing to commit remains a separate matter governed by the reward and penalty for the commit decision itself.

With such penalties in place, the extended game reduces to the case $p=q=1$, which is exactly the operative case that the endpoint analysis of Appendix \ref{section:pone} and Corollary \ref{cor:pone} delivers directly --- the two routes converge to the same analysis. Two caveats are worth noting. First, the word ``observable'' is important: peer-to-peer forwarding may not be directly verifiable by the protocol, since whether a specific node forwarded to another node is known, in the first instance, only to the sender itself; enforcing the penalty may thus require additional communication, auditing, or a nested consensus process. In protocols where attestations are signed and made publicly observable on-chain --- as with Ethereum's attestations --- missed-attestation penalties are institutionally plausible; in a pure peer-to-peer forwarding layer of the kind modeled by $p$ and $q$, additional machinery would be needed. We therefore treat forwarding penalties as an extension rather than as the baseline mechanism. Second, regarding \textit{correlated} penalties for non-forwarding (whereby the penalty increases in the fraction of validators that failed to forward, as in Ethereum's EIP-7716 proposal): in the continuum, they do not eliminate any further equilibria, since all profiles with $q<1$ are already eliminated by Lemma \ref{lem:penalty}; and because all nodes in our setup act independently, correlation adds no further bite --- correlated penalties appear aimed at scenarios where nominally independent nodes are controlled by the same entity, i.e., at group deviations, which lie beyond our (Nash-refining) solution concept.

Finally, we note that a non-forwarding penalty is the mirror image of the costly message sending in \mbox{\cite{amoussou2024committee}}\hskip0pt. There, sending a message is privately costly, so rational nodes may strategically withhold messages to economize; here, failing to forward is penalized, so rational nodes forward. The two also differ in origin and in role: the penalty arises from protocol design as an endogenous incentive, whereas the sending cost is a feature of the communication technology; and whereas our penalty serves to enforce full forwarding, their cost is a source of strategic withholding that can precipitate consensus failure, which they discipline through pivotality.

\section{A Finite-Node Benchmark}\label{sec:finite}

The continuum model is analytically useful because it makes local-information and higher-order-belief reasoning tractable. But BFT protocols in practice involve a finite number of nodes, and the continuum assumption has one consequence that deserves scrutiny: because every individual backup is atomistic and hence non-pivotal, her forwarding behavior cannot affect anyone's payoff --- which, in the extended game of Appendix \ref{section:endogenous}, is exactly why forwarding intensities are only weakly selected in equilibrium. This appendix presents a finite-node benchmark clarifying that this indifference is an artifact of the atomistic approximation, rather than a symptom of missing modeling elements (such as forwarding costs or penalties): once nodes are pivotal, the canonical full-communication behavior $p=q=1$ is supported by \textit{strict} forwarding incentives, without adding any additional modeling ingredient. The appendix is not a complete characterization of all finite-node equilibria --- fully solving a discrete-node model is intractable due to the complexity of belief updating --- but the full-communication profile is effectively deterministic and can be analyzed exactly.

Consider $n>4$ discrete nodes, of which $f>1$ are Byzantine and the rest are rational, with the same payoff structure as in Section \ref{sub:preferences} (including the common failure cost $\epsilon\geq0$, which no longer cancels here). Consider the following full-communication strategy profile: a rational leader sends $\texttt{message}$ to every backup ($p=1$); a rational backup who receives the leader's $\texttt{message}$ forwards it to every other node ($q=1$); and a rational backup commits if and only if she receives the leader's $\texttt{message}$ and at least $n-1-f$ signed $\texttt{messages}$ in total from other nodes (counting the leader's $\texttt{message}$ and forwarded confirmations; a backup does not self-forward).

\begin{proposition}[Finite-node full-communication benchmark]\label{prop:finite}
The full-communication strategy profile described above is an equilibrium if and only if
\begin{equation}\label{eq:finitecond}
 (n-1-f)(R+\epsilon)\geq fc.
\end{equation}
If the inequality is strict, full forwarding is strictly optimal against the worst-case Byzantine forwarding pattern.
\end{proposition}

\begin{proof}
We first verify the commit decision. Conditional on rational node $i$ being a backup, the leader is one of the other $n-1$ nodes, of which $n-1-f$ are rational and $f$ are Byzantine. At the candidate commit information set (leader's $\texttt{message}$ received and at least $n-1-f$ total $\texttt{messages}$), the worst-case posterior probability that the leader is rational is
\[
 \pi=\frac{n-1-f}{n-1},
\]
because Byzantine leaders can coordinate with Byzantine backups to mimic the information generated by a rational leader. If $i$ commits, her worst-case expected payoff at this information set is $\pi R+(1-\pi)(-c-\epsilon)$. If $i$ does not commit while all other rational nodes follow the proposed strategy, consensus fails for sure --- unlike in the continuum, node $i$ is pivotal because the profile requires every rational node to commit --- so her payoff is $-\epsilon$. Committing is thus optimal if and only if $\pi R+(1-\pi)(-c-\epsilon)\geq-\epsilon$, i.e., $\pi(R+\epsilon)\geq(1-\pi)c$, which upon substituting $\pi$ gives \eqref{eq:finitecond}. Conversely, if \eqref{eq:finitecond} fails, the prescribed commit rule is not sequentially optimal.

For information sets below the commit threshold, an induction argument parallel to that of Lemma \ref{lemma:B.not.commit} applies. A rational backup who receives fewer than $n-1-f$ total $\texttt{messages}$ knows the leader is Byzantine (under a rational leader every rational backup receives at least $n-1-f$). If she receives fewer than $f$ $\texttt{messages}$, she deems it possible that all of them came from Byzantine nodes and that other rational backups received no $\texttt{message}$ from the leader and hence cannot commit; worst-case reasoning then prescribes not committing. If she receives fewer than $2f-1$ $\texttt{messages}$, she deems it possible that $f-1$ of them came from Byzantine backups, so that some rational backup who did not forward to her (such a backup must exist, as otherwise she would have received at least $n-1-f$) received fewer than $f$ $\texttt{messages}$ and, per the previous step, does not commit; hence she does not commit either. Iterating in increments of $f-1$ covers all counts below $n-1-f$. A rational backup who receives at least $n-1-f$ $\texttt{messages}$ but none from the leader also knows the leader is Byzantine; since at most $n-2$ $\texttt{messages}$ can reach her, of which $f-1$ may be Byzantine, she deems it possible that other rational backups received as few as $n-f-2<n-1-f$ $\texttt{messages}$ and do not commit, so she does not commit.\footnote{Note that, with a discrete number of nodes, the edge case of the singleton-$\mathcal{E}^0$-equilibria of Corollary \ref{cor:pone} --- where a backup commits upon receiving the maximal count without the leader's $\texttt{message}$ --- disappears: other rational backups cannot receive a forwarded confirmation from this backup herself, so they would fall short of the threshold and fail to commit. Only in the continuum can others ignore a measure-zero node.}

Next we verify communication. A rational leader who sends to every backup obtains the consensus payoff $R$ whenever the commit incentive holds; any deviation that deprives some rational backup of the leader's signed $\texttt{message}$ prevents that backup from satisfying the commit rule and causes consensus failure, so no leader deviation is profitable. Finally, consider a rational backup $i$ who has received the leader's $\texttt{message}$. If $i$ withholds her confirmation from some node $j$, then under the worst-case Byzantine forwarding pattern, $j$ receives exactly one fewer signed $\texttt{message}$, falls below the threshold $n-1-f$, and does not commit --- so consensus fails and $i$ can do no better than $-\epsilon$. Following the strategy gives at least $-\epsilon$ by the commit incentive, and strictly more when \eqref{eq:finitecond} is strict. Thus full forwarding is optimal, and strictly so under strict inequality. Off-path information sets are assigned the prescribed non-commit action, which is optimal under the same worst-case reasoning as in the continuum.
\end{proof}

Proposition~\ref{prop:finite} says that once there are finitely many nodes, the textbook full-communication behavior --- the leader messages everyone and every backup forwards to everyone --- is an equilibrium exactly when the reward from agreement is large enough relative to the penalty. The key difference from the continuum is that each rational backup is pivotal: if one backup withholds a confirmation, a recipient may fall below the commit threshold and consensus may fail. This pivotality gives the backup a strict reason to forward --- no forwarding cost, non-forwarding penalty, or any other additional modeling element is needed. The common failure cost $\epsilon$ also matters here, because a single node's decision not to commit can itself cause failure; accordingly, $\epsilon$ appears in condition \eqref{eq:finitecond} and (weakly) relaxes it. Both forces are absent in the continuum model, which is precisely why the continuum features indifference over forwarding intensities (Appendix \ref{section:endogenous}).

Moreover, the equilibrium of Proposition \ref{prop:finite} is robust to introducing a per-message forwarding cost $e>0$, provided the cost is not too high. Withholding all confirmations yields $-\epsilon$ (consensus fails for sure under worst-case reasoning), while forwarding to all $n-1$ peers costs $(n-1)e$ and preserves the possibility of consensus; forwarding remains optimal as long as
\[
    \frac{n-1-f}{n-1}\left(\frac{n-1-f}{n-1}R + \frac{f}{n-1}(-c)\right) - (n-1)e > \frac{n-1-f}{n-1}(-\epsilon),
\]
where $\frac{n-1-f}{n-1}$ is the worst-case probability of reaching the commit threshold after receiving the leader's $\texttt{message}$. Two lessons follow. First, the incentive to forward comes from pivotality, and cannot be \textit{created} by forwarding costs: costs only work against forwarding, making equilibria with consensus outcomes harder (never easier) to sustain --- in the continuum they eliminate such equilibria altogether through free-riding, as discussed in Appendix \ref{subsec:costpenalty}. Second, pivotality is strong enough to sustain full forwarding for a range of positive costs.

\paragraph{Comparison with deterministic BFT.}
Condition \eqref{eq:finitecond} is not a stronger or weaker version of the classical deterministic BFT bounds (such as $f<n/3$ in partially synchronous settings): the two objects answer different questions. Classical BFT protocols seek safety, validity, and liveness across \textit{all} admissible executions. Our rational benchmark permits consensus failure in Byzantine-leader states, and asks instead when rational --- rather than honest --- nodes are willing to play the protocol's prescribed strategies. On the one hand, because our success criterion tolerates probabilistic failure, rational consensus may be sustainable for values of $f$ exceeding classical bounds, provided $(R+\epsilon)/c$ is high enough. On the other hand, because the incentive constraint \eqref{eq:finitecond} itself tightens as $f$ grows, rationality may also restrict the admissible $f$ from above in ways that have no counterpart in the classical analysis, where honest behavior is free. The relevant constraint, once payoffs are explicit, is an incentive-compatibility condition involving $(R+\epsilon)/c$ together with the posterior probability of a rational leader --- a different success criterion, not a competing bound.

Thus the comparison with deterministic BFT is
payoff-dependent:\footnote{In the continuum benchmark, the same comparison is also payoff-dependent, although the common failure cost $\epsilon$ drops out because individual nodes are atomistic. For fixed $p\in(0,1)$, Theorem~1 gives
$\min\{p,1-p\}(n-f)R\geq fc$, equivalently
$f/n\leq mR/(c+mR)$, where $m=\min\{p,1-p\}$. For a fixed $p$, this threshold exceeds $1/3$ if and only if $R/c>1/(2m)$. The maximal interior threshold is attained at $p=1/2$, where $f/n\leq R/(R+2c)$, which exceeds $1/3$ if and only if $R>c$. At the full-delivery endpoint $p=1$, Corollary~1 gives $f/n\leq R/(R+c)$, which exceeds $1/3$ if and only if $R>c/2$. Thus the continuum comparison, like the finite-node comparison, is governed by payoff ratios rather than by a universal Byzantine fraction.} allowing probabilistic failure relaxes the classical
worst-case requirement, while rationality introduces a new incentive constraint.

\section{Uncertain Byzantine mass}\label{sec:uncertain.f}
The model treats the Byzantine mass \(f\) as commonly known. This is a useful
benchmark. It isolates the paper's main economic mechanism: rational nodes use local message
counts to infer whether their information is consistent with a rational leader, while also reasoning
about what other rational nodes may have observed. In the fixed-\(f\) benchmark, this inference
problem is sharp because the mass of Byzantine nodes is not itself something to be learned from
the local count. Hence the message count is used to discipline beliefs about the leader's type and
about other rational nodes' information sets.

In some applications nodes may know only a distribution or an upper
bound on the number of Byzantine nodes. This issue is especially relevant in permissionless
systems, where entry and exit can make the realized Byzantine mass uncertain. This model delivers several insights that remain useful when the Byzantine mass is uncertain.
First, it identifies the relevant local statistic: the pair \((z,k)\), where \(z\) records whether the node
received the leader's message and \(k\) records the measure of signed backup attestations for the
same message. Second, it shows why the commit region is tied to the set of counts that can arise
under a rational leader. Third, it gives the payoff logic behind commitment: a rational node commits
only when the posterior probability of a rational leader is high enough to compensate for the
worst-case loss from committing when agreement fails. Uncertainty about \(f\) does not remove
these forces. It adds a further inference problem, because the same local count \(k\) may also convey
information about the realized Byzantine mass.

To make this point explicit, suppose nodes have a prior \(\mu\) over possible realized Byzantine
masses \(g\in[0,\bar f]\). Conditional on \(g\), the leader is rational with probability \((n-g)/n\) and
Byzantine with probability \(g/n\). For a fixed \(g\), if the leader is rational, the set of message
counts that can arise is
\[
S_g(p,q)
\equiv
\big[(n-g)pq,\,(n-g)pq+gp\big].
\]
Thus, after observing an exact count \(k\), the realized Byzantine masses consistent with a rational
leader are
\[
A(k)
\equiv
\{g\in[0,\bar f]: k\in S_g(p,q)\}.
\]
This set is absent from the fixed-\(f\) benchmark. It captures the new inference channel: the local
count \(k\) filters the prior over possible Byzantine masses.

Let \(\mathsf R\) denote the event that the leader is rational and \(\mathsf B\) the event that the
leader is Byzantine. For a Byzantine strategy profile \(b\in\mathcal B\), let
\[
\ell_{\mathsf R}^{b}(k\mid z,g)
\]
denote the likelihood of observing count \(k\), conditional on \(z\), realized Byzantine mass \(g\),
and a rational leader. This likelihood is zero whenever \(g\notin A(k)\). Let
\[
\ell_{\mathsf B}^{b}(z,k\mid g)
\]
denote the likelihood of observing the local information \((z,k)\), conditional on realized Byzantine
mass \(g\) and a Byzantine leader. Finally, define
\[
a_z
\equiv
\begin{cases}
p, & z=1,\\
1-p, & z=0.
\end{cases}
\]
Then, for a fixed Byzantine strategy profile \(b\), Bayes' rule gives
\[
\rho_z^b(k)
\equiv
\Pr(\mathsf R\mid z,k;b)
=
\frac{
a_z\int_{A(k)}(n-g)\ell_{\mathsf R}^{b}(k\mid z,g)\,d\mu(g)
}{
a_z\int_{A(k)}(n-g)\ell_{\mathsf R}^{b}(k\mid z,g)\,d\mu(g)
+
\int_0^{\bar f}g\ell_{\mathsf B}^{b}(z,k\mid g)\,d\mu(g)
}.
\label{eq:UF}
\]
Expression~\eqref{eq:UF} nests the fixed-\(f\) logic but adds an extra layer. In the fixed-\(f\) model,
there is no updating about the Byzantine mass, so the commitment problem depends on whether
the observed information is consistent with a rational leader and on the posterior probability of
the leader's type. With uncertain \(f\), the exact count \(k\) also changes beliefs about \(g\), and
therefore changes the posterior probability that the leader is rational.

In the ambiguity-averse version of the model, rational nodes evaluate Byzantine strategies
conservatively. Thus the relevant belief for the commit decision is
\[
\underline{\rho}_z(k)
\equiv
\inf_{b\in\mathcal B(z,k)} \rho_z^b(k),
\]
where \(\mathcal B(z,k)\) is the set of Byzantine strategy profiles under which the observed
information \((z,k)\) has positive likelihood. A rational node who commits at information set
\((z,k)\) receives \(R\) if the leader is rational and the rational-leader agreement outcome obtains,
but faces the worst-case payoff \(-c\) if the leader is Byzantine. Therefore, commitment at
\((z,k)\) requires
\[
\underline{\rho}_z(k)R
-
\bigl(1-\underline{\rho}_z(k)\bigr)c
\geq 0,
\]
or equivalently,
\[
\frac{R}{c}
\geq
\frac{1-\underline{\rho}_z(k)}{\underline{\rho}_z(k)}.
\tag{IC-UF}
\]

This expression clarifies what the fixed-\(f\) benchmark contributes. In the benchmark, the posterior
beliefs take the simple form
\[
\rho_1(f)=\frac{p(n-f)}{p(n-f)+f}
\qquad \text{and} \qquad
\rho_0(f)=\frac{(1-p)(n-f)}{(1-p)(n-f)+f},
\]
and the reward-to-penalty condition follows directly from these two posteriors. With uncertain
\(f\), the same payoff logic applies, but the scalar posterior \(\rho_z(f)\) is replaced by the
count-dependent posterior \(\underline{\rho}_z(k)\). The fixed-\(f\) model therefore provides the
building block for the richer model: it identifies how local information maps into commitment
incentives when the node's uncertainty is about the leader's type and other nodes' information
sets. Random \(f\) preserves this logic but adds learning about the realized Byzantine mass.

The additional inference problem can be economically important. Counts near the boundary of the
range associated with a high Byzantine mass may be consistent with a rational leader only for
large values of \(g\), and may therefore induce a lower posterior that the leader is rational. In such
cases, a commit rule based only on an upper bound \(\bar f\) need not be sequentially optimal
without further assumptions on the prior \(\mu\) and the likelihoods induced by Byzantine strategies.
A full Bayesian characterization would therefore require specifying these objects. Our fixed-\(f\)
analysis should instead be read as the transparent benchmark that isolates the paper's central
mechanism: local information and worst-case reasoning determine when rational nodes are willing
to turn messages into consensus outcomes.

\section{Proof that equilibrium with a consensus outcome does not exist when $p=0$}\label{sec:p=0}

\begin{proof}
	We prove by induction. First, any rational node $i$ who receives some $k^0<f$ invokes $B\in\mathcal{B}^z(k^0)$ and sees it possible that other rational nodes do not receive any $\texttt{messages}$ and thus do not commit. Therefore $i$ does not commit either.

	Now suppose any rational node $i$ who receives some $k^{m-1}<m f$ $\texttt{messages}$ does not commit. Then for any rational node $i$ who receives some $k^{m}<(m+1) f$ $\texttt{messages}$, she can invoke $B\in\mathcal{B}^z(k^{m})$ and sees it possible that other rational nodes receive fewer than $k^{m-1}$ $\texttt{messages}$ and thus do not commit. Therefore $i$ does not commit, either.
\end{proof}

\section{Proof of Lemma~\ref{lemma:B.not.commit}}\label{sec:proof.lem3}

\begin{proof}
	We first prove by induction that if a rational node $i$ knows the leader is Byzantine and has information $I_i=\{z,k\}$ where $k < (n-f) p q + f$, then there exists a Byzantine strategy in $\mathcal{B}^z(k)$ such that a positive measure of rational nodes do not commit.

	In Step 1 of the induction argument, consider a rational node $i$ who knows the leader is Byzantine and receives some $k^0<f$ $\texttt{messages}$.
	Byzantine strategy profile $B\in\mathcal{B}^z(k^0)$ with $l=0$ (as illustrated in Figure \ref{fig:A01}) would result in all other rational backups nodes receiving no \texttt{messages}, which makes it impossible for them to commit. If this is the case, there is no consensus on $\texttt{message}$, and thus,  $\min_{B\in\mathcal{B}} \mathbb{E}\left[u_i(commit, A^*_{-i}, B) | \{z,k^0\}\right]\leq u_i(commit, A_{-i}^*; B\in\mathcal{B}^z(k^0) ; \overline{\mathcal{R}})=-c$. Compared to the utility 0 from not committing, rational node $i$ would strictly prefer not committing to $\texttt{messsage}$.

	In Step 2 of the induction argument, assuming that any rational node who receives $k^{m-1} \in [(m-1)f, m f) \cap [0, (n-f)pq+f)$ $\,\texttt{messages}$ and knows that the leader is Byzantine does not commit, we prove that a rational node $i$ receiving $k^m \in [m f, (m+1)f) \cap [0, (n-f)pq+f) $ $\,\texttt{messages}$ and who knows the leader is Byzantine also strictly prefers not committing.
	This is because a Byzantine strategy profile $B\in\mathcal{B}^z(k^m)$ with $l=0$ would result in all other rational nodes receiving $k^m\!-\!f\in\big[(m-1) f, mf\big) \cap [0, (n-f)pq) $ \texttt{messages}. Since $k^m\!-f\!<(n-f)pq$, these nodes definitely know that the leader is Byzantine as neither $\{0,k^m\!-\!f\}$, nor $\{1,k^m\!-\!f\}$ are within $\mathcal{I}^R$, and thus they do not commit by the induction assumption. Then, $\min_{B\in\mathcal{B}} \mathbb{E}[u_i(commit, A^*_{-i}, B) | \{z,k^m\}]\leq u_i(commit, A_{-i}^*; B\in\mathcal{B}^z(k^m) ; \overline{\mathcal{R}})=-c$ and backup~$i$ does not commit to $\texttt{message}$.

	We next prove by induction that when $p<1$, if a rational node $i$ knows the leader is Byzantine and has information $I_i=\{z,k\}$ where $k \geq (n-f) p q + f$, then there also exists a Byzantine strategy in $\mathcal{B}^z(k)$ such that a positive measure of rational nodes do not commit.

	In Step 1 of the induction argument, consider a rational node $i$ who knows the leader is Byzantine and receives some $k^0 \in [(n-f) p q + f, (n-f) p q + p f + f )$ $\texttt{messages}$. There exists $B\in\mathcal{B}^z(k^0)$ within which all other rational backups nodes receive $k' = (n-f)pq+pf + \delta \in ((n-f)pq+pf,(n-f)pq+f)$ $\,\texttt{messages}$, so they infer that the leader is Byzantine and do not commit by the first part on $k'<(n-f)pq+f$.\footnote{This happens when $l=f-(k^0-k')$.}
	Thus, node~$i$'s utility from committing is $-c$, and she does not commit.

	In Step 2 of the induction argument, assuming that any rational node who receives $k^{m-1} \in [(n-f) p q + p f + (m-1)f, (n-f) p q + p f + m f) \cap [(n-f) p q + f, (n-f) q + f] $ $\,\texttt{messages}$ and knows that the leader is Byzantine does not commit, we prove that a rational node $i$ receiving $k^m \in [(n-f) p q + p f + m f, (n-f) p q + p f + (m+1)f) \cap [(n-f) p q + f, (n-f) q + f] $ $\,\texttt{messages}$ and who knows the leader is Byzantine also strictly prefers not committing.
	This is because a Byzantine strategy profile $B\in\mathcal{B}^z(k^m)$ with $l=0$ would result in all other rational nodes receiving $k^m\!-\!f\in\big[(n-f) p q + p f + (m-1) f, (n-f) p q + p f + mf\big) \cap [(n-f) p q + f, (n-f) q + f] $ \texttt{messages}. Since for $p<1$, $k^m-f \geq (n-f)pq + f > (n-f)pq + p f$, these nodes definitely know that the leader is Byzantine, and thus do not commit by the induction assumption. Then, $\min_{B\in\mathcal{B}} \mathbb{E}[u_i(commit, A^*_{-i}, B) | \{z,k^m\}]\leq u_i(commit, A_{-i}^*; B\in\mathcal{B}^z(k^m) ; \overline{\mathcal{R}})=-c$ and backup~$i$ does not commit to $\texttt{message}$.

	Note that we cannot use the induction argument for $k>(n-f)q+f$, as then $\mathcal{B}^z(k)$ would not be well defined. However, since receiving $k>(n-f)q+f$ is off equilibrium path, by our earlier specification, a rational node expects that a positive measure of rational nodes do not commit. Therefore, for any $z$ and any $k$, we obtain that rational node~$i$'s expected utility of committing \texttt{message} is $-c$, if she knows that the leader is Byzantine and the node does not commit.
\end{proof}

\section{Proof of Proposition~\ref{coro:E=S}}\label{sec:proof.prop1}
\begin{proof}
	We start by showing that for $p<1$ a rational backup commits if and only if her local information is consistent with the leader being rational, i.e., $k\in \mathcal{E}^z \iff \{z,k\}\in\mathcal{I}^R $.
	The ``only if'' part, i.e., $k\in \mathcal{E}^z \implies \{z,k\}\in\mathcal{I}^R$, is then an immediate outcome of Lemma~\ref{lemma:B.not.commit}:
	If a rational node~$i$'s commit-stage information set is not consistent with a rational leader, i.e. $I_i\notin \mathcal{I}^R$, then $i$ infers that the leader is definitely Byzantine, i.e., $\mathbb{P}(\overline{\mathcal{R}}|B,I_i\notin\mathcal{I}^R)=1$. By Lemma~\ref{lemma:B.not.commit}, node~$i$ does not commit, thus $\{z,k\}\notin \mathcal{I}^R \implies k\notin \mathcal{E}^z$ or equivalently, $k\in \mathcal{E}^z \implies \{z,k\}\in\mathcal{I}^R$.

	We prove the ``if'' part by contradiction: for any $z=\{0,1\}$, we show that if there exists $g$ such that $\{z,g\}\in\mathcal{I}^R$ and $g\neq \mathcal{E}^z$, then $\mathcal{E}^z=\emptyset$.
	Fix $z$. Suppose that there exists $g$ such $\{z,g\}\in\mathcal{I}^R$ and $g\neq \mathcal{E}^z$. Any rational node with a commit-stage information set $\{z,k\}\in \mathcal{I}^R$ knows that the leader can be either Byzantine or rational. If the leader is Byzantine, then by Lemma~\ref{lemma:B.not.commit} committing to $\texttt{message}$ yields utility $-c$. If the leader is rational, there exists a strategy for the Byzantine backup nodes such that a positive measure of rational nodes $j\neq i$ end up with $I_j=\{z,g\}$. For example, when all Byzantine nodes forward $\texttt{messages}$ to $i$ with probability $b(k)$ and all other rational nodes with probability $b(g)$, where $(n-f)pq+b(k)\, pf=k$ and $(n-f)p q+b(g)\, pf=g$, then almost all rational nodes receive $g$ $\texttt{messages}$, and a positive measure of them will get $\{z,g\}$ and thus do not commit by assumption.

	Denote $\hat{B}$ as a Byzantine strategy profile so that if the leader is Byzantine, $\hat{B}\in \mathcal{B}^z(k)$ and a positive measure of rational nodes receive $k<(n-f)pq$, and if the leader is rational, then a positive measure of rational nodes receive $g$ $\texttt{messages}$. In such a case, for any $I_i=\{z,k\}\in\mathcal{I}^R$ we have
	\begin{align*}
	\hspace*{-.2cm} \min_{B\in\mathcal{B}} \mathbb{E}[u_i(commit, A^*_{-i})| B, I_i] =  &   \min_{B\in\mathcal{B}} \left\{ \mathbb{P}(\mathcal{R}|B, I_i) u_i(commit, A_{-i}^*| B , \mathcal{R}) + \mathbb{P}(\overline{\mathcal{R}}|B, I_i) u_i(commit, A_{-i}^*| B , \overline{\mathcal{R}}) \right\} \\
	\leq & \mathbb{P}(\mathcal{R}|\hat{B}, I_i) \underbrace{u_i(commit, A_{-i}^*| \hat{B} , \mathcal{R})}_{=-c} + \mathbb{P}(\overline{\mathcal{R}}|\hat{B}, I_i) \underbrace{u_i(commit, A_{-i}^*| \hat{B} , \overline{\mathcal{R}})}_{-c}
	=  -\!c<0.
	\end{align*}

	When $p=1$, the above proof logic directly applies for a node with $z=1$. Those with $z=0$ would infer the leader is Byzantine, and thus (i) does not commit if $k<(n-f)q + f$ (Lemma~\ref{lemma:B.not.commit}), or (ii) commit if $k=(n-f)q+f$, because she infers that all other rational nodes (other than a zero measure) have  $\{z,k\}\in\mathcal{I}^1$ and thus commit.
\end{proof}

\section{Byzantine Adversaries with Objective to ``Destroy Consensus''}\label{AppendixSection:Destroying}

In our analysis so far, the Byzantine leader commanding all Byzantine nodes can take any action, and rational nodes are ambiguity averse about Byzantine strategies. Here we compare this setting with an alternative setting in which an adversary who commands all Byzantine nodes and simply has an objective to prevent consensus, i.e., minimize the probability of reaching consensus. For the purpose of this discussion, we call such player a Destructive adversary ($D$). Throughout this appendix, rational nodes play a strategy profile with communication intensities $(p,q)$ --- that is, we work within the extended game of Appendix \ref{section:endogenous}, in which communication choices are part of the strategy space.

Consider a set of possible strategies for $D$. They consist of probabilities that rational and Byzantine back-up nodes receive \texttt{message} from the Byzantine leader and that Byzantine nodes forward these messages (rational nodes forward with probability $q$, according to the rational nodes strategy). $D$ strategies do not need to be symmetric; for example, $D$ can target some rational nodes with more forwarded \texttt{messages} than other nodes.

Now, suppose that $D$'s objective is to minimize the probability of achieving consensus. There are two observations relevant here: (i) $D$ can assure that the consensus fails when it is the leader, and (ii) $D$ cannot prevent consensus when the leader is rational.

The first observation is straightforward. In our base model, we allow the Byzantine leader to mimic a rational leader, but this is a dominated strategy for the Destructive adversary. Whatever $\mathcal{E}^0$ and $\mathcal{E}^1$ are, the Destructive Byzantine leader can assure that a positive measure of rational nodes receives \texttt{messages} outside of that range. Once $D$ is playing such a strategy, there is no beneficial deviation for $D$ when it is a leader. That means that in equilibrium consensus fails with probability at least $\frac{f}{n}$.

The second observation is that consensus cannot fail with probability higher than $\frac{f}{n}$, if the reward $R$ is sufficiently high. To see why the second observation holds, consider a strategy $d$ for $D$ and strategy $(p,q,\mathcal{E}^z)$ for rational nodes. We show this claim in the following two steps.
\begin{enumerate}
    \item Since $D$ will not play a dominated strategy, some of the rational nodes receive information sets $\{z,k\}\not\in\mathcal{I}^R$ when the leader is Byzantine. When the leader is rational, all rational nodes will receive information sets $\{z,k\}\in\mathcal{I}^R$. Note, however, that there may be some information sets $\{z,k\}\in\mathcal{I}^R$ that are not reachable with the strategies $d$ and $(p,q,\mathcal{E}^z)$. We assume that when a rational node arrives at an information set in $\mathcal{I}^R$ which is not reachable with these strategies, it will interpret it as a deviation of Byzantine backups when the leader is rational. (There is no profitable deviation for $D$ when it is a leader.)

    \item
A rational node never commits if received messages are not consistent with a rational leader, i.e., $\{z,k\}\not\in\mathcal{I}^R$, except for the singleton $\mathcal{E}^0$ when $p=1$.\footnote{Note that this occurs when $D$ plays a dominated strategy of fully mimicking a Rational leader. So it will not be played in an equilibrium with a $D$.} An equilibrium with rational nodes committing when receiving messages consistent with a Rational leader exists if and only if for all $i$ and all $\{z,k\}\in\mathcal{I}^R$, $\mathbb{E}[u_i(commit, A^*_{-i})|d, \{z,k\}]\geq 0$. That is,
\begin{align}
   & \forall_i\, \forall_{\{z,k\}\in\mathcal{I}^R} \quad \mathbb{P}_i(\mathcal{R}|d, \{z,k\})\, R +
	\Big(1 -
	\mathbb{P}_i\big(\mathcal{R}|d, \{z,k\}\big) \Big)
	\left(-c \right) \geq 0 \notag\\
 \iff &  \min_{i,\,\{z,k\}\in\mathcal{I}^R} \, \mathbb{P}_i\big(\mathcal{R}|d, \{z,k\}\big)\, R +
	\Big(1 -
	\mathbb{P}_i\big(\mathcal{R}|d, \{z,k\}\big) \Big)
	\left(-c \right) \geq 0 \notag\\
 \iff & \min_{i,\,\{z,k\}\in\mathcal{I}^R} \, \mathbb{P}_i\big(\mathcal{R}|d, \{z,k\}\big)\, (R +c) -c\geq 0. \label{commit}
\end{align}

Note that $\min_{i,\,\{z,k\}\in\mathcal{I}^R} \, \mathbb{P}_i$, the minimum posterior that the leader is Rational given an information set $\{z,k\}\in\mathcal{I}^R$ is always positive, even for the sets not reachable on the equilibrium path. Therefore, there always exists large enough $R$ that \eqref{commit} holds. For such parameters, the system will achieve consensus every time the leader is Rational, no matter what is the strategy of the Byzantine back-ups.

\end{enumerate}

Now we show that any strategy $d$ of $D$ such that positive measure of rational nodes gets messages outside of $\mathcal{I}^R$, and any strategy $(p,q,\mathcal{E}^z)$ of rational nodes constitutes an equilibrium with a consensus outcome as long as~\eqref{commit} holds. To see this, whatever is $D$'s strategy, as long as some positive measure of rational nodes gets messages outside of $\mathcal{I}^R$, there is no profitable deviation for $D$. Deviation when $D$ is a leader is not beneficial, as $D$ already breaks the consensus in such a case. And possible deviation of Byzantine backup nodes when the leader is rational is already accounted for in $\mathcal{I}^R$. Similarly, there is no beneficial deviation for rational leader and as well as rational backup nodes. Finally, gridlock equilibrium is still possible when no rational node commits as she does not expect other nodes to commit; note that Destructive adversary cannot unilaterally induce this equilibrium.\footnote{In all equilibria with consensus outcomes with sufficiently high reward $R$, the probability of achieving consensus is $\frac{n-f}{n}$, which is the probability that the leader is rational. While the Destructive adversary seeks to minimize this probability, no strategy can lower it below $\frac{n-f}{n}$.}

Finally, the main result of this Appendix is the comparison already presented in Section \ref{sec:destructive}, which we do not repeat in full: with $D$'s strategy of not sending any messages as a leader
and the off-equilibrium beliefs specified above,
condition \eqref{commit} becomes $R\geq 0$ (a rational node receiving messages in $\mathcal{I}^R$ holds posterior belief 1 that the leader is rational), so an equilibrium with a consensus outcome exists for any positive reward --- whereas ambiguity aversion towards a Byzantine adversary requires at least $R\geq \frac{f}{n-f} c$ (Theorem \ref{maintheorem} and Corollary \ref{cor:pone}). Beyond the discussion in Section \ref{sec:destructive}, note one additional source of multiplicity of equilibria in this setting: multiple strategies between which $D$ is indifferent, as it cannot improve upon its objective.
Under ambiguity aversion, rational nodes anticipate Byzantine strategy that minimizes their payoffs. Yet, a Byzantine adversary seeking to minimize the probability of achieving consensus gains nothing by minimizing the nodes' payoffs when the consensus is achieved.

\bibliographystyle{aea} \bibliography{science}

\end{document}